\documentclass[aps,physrev,reprint,superscriptaddress,nofootinbib]{revtex4-2}

\usepackage{aas_macros}
\usepackage{amsmath, amssymb, bm}
\usepackage{tikz}
\usepackage{graphicx}%
\usepackage{subcaption}
\usepackage{array,booktabs,multirow}
\usepackage{dcolumn}%
\usepackage{acronym}
\usepackage{xspace}
\usepackage{xcolor}
\usepackage[shortlabels]{enumitem}
\usepackage{hyperref}
\usepackage[noabbrev,capitalize]{cleveref}
\usepackage{accents}

\newcommand{\ias}{\affiliation{School of Natural Sciences, Institute for Advanced Study, 1 Einstein Drive, Princeton, New Jersey, 08540, USA}}

\newcommand{\Princeton}{\affiliation{Department of Astrophysical Sciences, Princeton University, Princeton, New Jersey 08544, USA}}

\newcommand\Msun{\ensuremath{\mathrm{M}_\odot}\xspace}

\newcommand\h{\ensuremath{\mathrm{h}}\xspace}
\newcommand\sh{\ensuremath{\mathrm{sh}}\xspace}

\newcommand\acosh{\ensuremath{\operatorname{acosh}}\xspace}
\newcommand\acos{\ensuremath{\operatorname{acos}}\xspace}

\newcommand\di{\ensuremath{\mathrm{d}}\xspace}
\newcommand\vecx{\ensuremath{\bm{x}}\xspace}
\newcommand\vecy{\ensuremath{\bm{y}}\xspace}
\newcommand\vecz{\ensuremath{\bm{z}}\xspace}
\newcommand\vecu{\ensuremath{\mathbf{u}}\xspace}
\newcommand\vecv{\ensuremath{\mathbf{v}}\xspace}
\newcommand\vectheta{\ensuremath{\bm{\theta}}\xspace}
\newcommand\veclam{\ensuremath{\bm{\lambda}}\xspace}
\newcommand\veceta{\ensuremath{\bm{\eta}}\xspace}
\newcommand\vecxi{\ensuremath{\bm{\xi}}\xspace}

\newcommand{\appropto}{\mathrel{\vcenter{
  \offinterlineskip\halign{\hfil$##$\cr
    \propto\cr\noalign{\kern2pt}\sim\cr\noalign{\kern-2pt}}}}}

\acrodef{LSC}[LSC]{LIGO Scientific Collaboration}
\acrodef{LVK}{LIGO-Virgo-KAGRA}
\acrodef{BH}{black hole}
\acrodef{NS}{neutron star}
\acrodef{PN}{Post-Newtonian}
\acrodef{BBH}{binary black-hole}
\acrodef{BNS}{binary neutron-star}
\acrodef{NSBH}{neutron-star black-hole}
\acrodef{GW}{gravitational wave}
\acrodef{PSD}{power spectral density}
\acrodef{LIGO}{LIGO}
\acrodef{aLIGO}{aLIGO}
\acrodef{GR}{general relativity}
\acrodef{PE}{parameter estimation}
\acrodef{SNR}{signal-to-noise ratio}

\acrodef{GO}{geometric optics}
\acrodef{WO}{wave optics}
\acrodef{DM}{dark matter}
\acrodef{CDM}{cold dark matter}
\acrodef{WDM}{warm dark matter}
\acrodef{SIDM}{self-interacting dark matter}
\acrodef{SIS}{singular isothermal sphere}
\acrodef{gSIS}{generalized singular isothermal sphere}
\acrodef{NFW}{Navarro–Frenk–White}

\acrodef{shL}{subhalo lensing}
\acrodef{SL}{strong lensing}
\acrodef{CL}{compound lensing}
\acrodef{SHMF}{subhalo mass function}
\acrodef{VDF}{velocity dispersion function}

\acrodef{3G}{third-generation}

\newcommand{\RSLallOfourMin}{\ensuremath{0.16}}

\newcommand{\RSLallOfourSad}{\ensuremath{0.065}}

\newcommand{\RSLallOfourTot}{\ensuremath{0.22}}

\newcommand{\RCLOfourMinCDM}{\ensuremath{1\cdot10^{-3}}}
\newcommand{\pCLOfourMinCDM}{\ensuremath{9\cdot10^{-3}}}

\newcommand{\RCLOfourSadCDM}{\ensuremath{2\cdot10^{-9}}}
\newcommand{\pCLOfourSadCDM}{\ensuremath{2\cdot10^{-8}}}

\newcommand{\RCLOfourTotCDMWO}{\ensuremath{6\cdot10^{-7}}}
\newcommand{\pCLOfourTotCDMWO}{\ensuremath{4\cdot10^{-6}}}

\newcommand{\pCLratioAllOfourTotCDM}{\ensuremath{10}}

\newcommand{\RCLOfourMinSIDMa}{\ensuremath{3\cdot10^{-3}}}
\newcommand{\pCLOfourMinSIDMa}{\ensuremath{2\cdot10^{-2}}}

\newcommand{\RCLOfourSadSIDMa}{\ensuremath{3\cdot10^{-6}}}
\newcommand{\pCLOfourSadSIDMa}{\ensuremath{5\cdot10^{-5}}}
\newcommand{\RCLOfourTotSIDMaOom}{\ensuremath{10^{-3}}}

\newcommand{\RCLOfourTotSIDMaWO}{\ensuremath{3\cdot10^{-6}}}
\newcommand{\pCLOfourTotSIDMaWO}{\ensuremath{2\cdot10^{-5}}}

\newcommand{\pCLratioAllOfourTotSIDMa}{\ensuremath{5}}

\newcommand{\RCLOfourMinSIDMb}{\ensuremath{9\cdot10^{-3}}}
\newcommand{\pCLOfourMinSIDMb}{\ensuremath{6\cdot10^{-2}}}

\newcommand{\RCLOfourSadSIDMb}{\ensuremath{2\cdot10^{-5}}}
\newcommand{\pCLOfourSadSIDMb}{\ensuremath{2\cdot10^{-4}}}

\newcommand{\RCLOfourTotSIDMbWO}{\ensuremath{1\cdot10^{-5}}}
\newcommand{\pCLOfourTotSIDMbWO}{\ensuremath{8\cdot10^{-5}}}

\newcommand{\RSLallthreeGMin}{\ensuremath{150}}

\newcommand{\RSLallthreeGSad}{\ensuremath{150}}

\newcommand{\RSLallthreeGTot}{\ensuremath{300}}

\newcommand{\RCLthreeGMinCDM}{\ensuremath{0.1}}
\newcommand{\pCLthreeGMinCDM}{\ensuremath{8\cdot10^{-4}}}

\newcommand{\RCLthreeGSadCDM}{\ensuremath{6\cdot10^{-7}}}
\newcommand{\pCLthreeGSadCDM}{\ensuremath{4\cdot10^{-9}}}

\newcommand{\RCLthreeGTotCDM}{\ensuremath{0.1}}
\newcommand{\pCLthreeGTotCDM}{\ensuremath{8\cdot10^{-4}}}

\newcommand{\RCLthreeGTotCDMWO}{\ensuremath{5\cdot10^{-5}}}
\newcommand{\pCLthreeGTotCDMWO}{\ensuremath{3\cdot10^{-7}}}

\newcommand{\WOpercthreeGCDM}{\ensuremath{0.04\,\%}}

\newcommand{\pCLratioAllthreeGTotCDM}{\ensuremath{2}}

\newcommand{\RCLthreeGMinSIDMa}{\ensuremath{0.5}}
\newcommand{\pCLthreeGMinSIDMa}{\ensuremath{3\cdot10^{-3}}}

\newcommand{\RCLthreeGSadSIDMa}{\ensuremath{3\cdot10^{-2}}}
\newcommand{\pCLthreeGSadSIDMa}{\ensuremath{2\cdot10^{-4}}}

\newcommand{\pCLthreeGTotSIDMa}{\ensuremath{3\cdot10^{-3}}}

\newcommand{\RCLthreeGTotSIDMaWO}{\ensuremath{7\cdot10^{-4}}}
\newcommand{\pCLthreeGTotSIDMaWO}{\ensuremath{5\cdot10^{-6}}}

\newcommand{\pCLratioAllthreeGTotSIDMa}{\ensuremath{1}}

\newcommand{\RCLthreeGMinSIDMb}{\ensuremath{2}}
\newcommand{\pCLthreeGMinSIDMb}{\ensuremath{1\cdot10^{-2}}}

\newcommand{\RCLthreeGSadSIDMb}{\ensuremath{0.1}}
\newcommand{\pCLthreeGSadSIDMb}{\ensuremath{1\cdot10^{-3}}}

\newcommand{\RCLthreeGTotSIDMbWO}{\ensuremath{3\cdot10^{-3}}}
\newcommand{\pCLthreeGTotSIDMbWO}{\ensuremath{2\cdot10^{-5}}}

\newcommand{\WOpercthreeGSIDMb}{\ensuremath{0.2\,\%}}

\newcommand{\fracMgtpCLthreeGTotCDM}{\ensuremath{96\,\%}}

\newcommand{\fracMgtpCLthreeGTotSIDMa}{\ensuremath{79\,\%}}

\begin{document}

\AddToHook{cmd/appendix/before}{\crefalias{section}{appendix}}

\rule{0pt}{0pt} %

\title{Astrophysical rates of gravitational wave lensing by dark matter subhalos}

\author{April Qiu Cheng}
\email{aqcheng@princeton.edu}
\Princeton

\author{Mark Ho-Yeuk Cheung}
\ias

\date{\today}

\begin{abstract}
The lensing of \acfp{GW} from dark matter substructure has garnered significant interest recently. 
GWs observable by ground-based detectors can probe the dark matter substructure within galaxy lenses, and in turn, the diffraction lensing of \acp{GW} by such substructure has been invoked to interpret exceptional events or motivate searches with lensed waveforms.
In this paper, we study the astrophysical rates of lensing by dark matter subhalos in the traditional collisionless \ac{CDM} paradigm, as well as \ac{SIDM} scenarios where the core collapse of \ac{SIDM} subhalos can greatly enhance their lensing cross-section relative to \ac{CDM}.
Using realistic source and lens populations, we find that the conditional probability of subhalo lensing given strong lensing by the host halo is  $\sim \pCLthreeGTotCDM$ (\pCLthreeGTotSIDMa) in \ac{CDM} (\ac{SIDM}), assuming 20\% of \ac{SIDM} subhalos are collapsed at the lens redshift.
In all scenarios, we estimate that wave optics effects constitute $\lesssim \WOpercthreeGSIDMb$ of the rate relative to geometric optics, and $\approx\fracMgtpCLthreeGTotCDM$~(\fracMgtpCLthreeGTotSIDMa) of the total probability comes from the most massive subhalos with infall virial mass $M_\sh > 10^9~\Msun$, corresponding to a typical time delay of order hours.
We conclude that the probability of lensing by dark matter substructure given strong lensing is unlikely for all \ac{GW} events.
While $\lesssim \RCLOfourTotSIDMaOom $ compound lensed events are expected per year in O4 in \ac{CDM} or \ac{SIDM}, $\sim 1$ event per year is expected with third-generation detector networks in \ac{SIDM}, compared to $\sim \RCLthreeGTotCDM$ for \ac{CDM}.
Therefore, the confident detection of such a compound lensed event with future detector networks would place strong constraints on the nature of dark matter.
\end{abstract}

\maketitle

\section{Introduction}

\begin{table*}[t]
    \centering
    \setlength{\tabcolsep}{12pt}
    \begin{tabular}{c@{\hspace{1em}}c@{\hspace{1.5em}}cccc}
    \toprule
     & & & \acs{CDM} & \acs{SIDM} ($f_{\rm coll}=0.2$) & \acs{SIDM} ($f_{\rm coll}=1$) \\
    \midrule
    \multirow[c]{3}{*}{O4} & \multirow[c]{3}{*}{$p({\rm CL} | {\rm det})$} & minimum & \pCLOfourMinCDM & \pCLOfourMinSIDMa & \pCLOfourMinSIDMb \\
     &  & saddle & \pCLOfourSadCDM & \pCLOfourSadSIDMa & \pCLOfourSadSIDMb \\
     &  & wave optics & $\lesssim \pCLOfourTotCDMWO$ & $\lesssim \pCLOfourTotSIDMaWO$ & $\lesssim \pCLOfourTotSIDMbWO$ \\
    \midrule
    \multirow[c]{3}{*}{3G} & \multirow[c]{3}{*}{$p({\rm CL})$} & minimum & \pCLthreeGMinCDM & \pCLthreeGMinSIDMa & \pCLthreeGMinSIDMb \\
     &  & saddle & \pCLthreeGSadCDM & \pCLthreeGSadSIDMa & \pCLthreeGSadSIDMb \\
     &  & wave optics & $\lesssim \pCLthreeGTotCDMWO$ & $\lesssim \pCLthreeGTotSIDMaWO$ & $\lesssim \pCLthreeGTotSIDMbWO$ \\
    \midrule
    \midrule
    \multirow[c]{3}{*}{O4} & \multirow[c]{3}{*}{$R_{\rm CL, det}$ [yr$^{-1}$]} & minimum & \RCLOfourMinCDM & \RCLOfourMinSIDMa & \RCLOfourMinSIDMb \\
     &  & saddle & \RCLOfourSadCDM & \RCLOfourSadSIDMa & \RCLOfourSadSIDMb \\
     &  & wave optics & $\lesssim \RCLOfourTotCDMWO$ & $\lesssim \RCLOfourTotSIDMaWO$ & $\lesssim \RCLOfourTotSIDMbWO$ \\
    \midrule
    \multirow[c]{3}{*}{3G} & \multirow[c]{3}{*}{$R_{\rm CL}$ [yr$^{-1}$]} & minimum & \RCLthreeGMinCDM & \RCLthreeGMinSIDMa & \RCLthreeGMinSIDMb \\
     &  & saddle & \RCLthreeGSadCDM & \RCLthreeGSadSIDMa & \RCLthreeGSadSIDMb \\
     &  & wave optics & $\lesssim \RCLthreeGTotCDMWO$ & $\lesssim \RCLthreeGTotSIDMaWO$ & $\lesssim \RCLthreeGTotSIDMbWO$ \\
    \bottomrule
    \end{tabular}
    \caption{\label{tab:results} The main results of this paper. Compound lensing (CL, subhalo lensing given strong lensing by the host halo) probabilities and rates for our three \acf{DM} scenarios: \acf{CDM}, \acf{SIDM} assuming that $f_{\rm coll}=0.2$ of subhalos have gravothermally collapsed, and an extreme \ac{SIDM} scenario in which all subhalos are collapsed. The cross-sections of subhalos near minimum macro-images (outside host critical curve) are generally much larger than those near saddle macro-images (inside host critical curve), and the rates and probabilities of detectable diffraction from wave optics (including both minimum and saddle macro-images) is typically several orders of magnitude below the bulk of the contribution from geometric optics. Uncertainties in the subhalo surface density are the dominant source of error, introducing an uncertainty range spanning approximately an order of magnitude.}
\end{table*}

\acresetall

Unexpected features in a detected \ac{GW} could be consistent with multiple explanations, including non-stationary noise transients, waveform systematics, deviations from general relativity, and gravitational lensing \cite{Hegde:2026anm,Shan:2025jpt,Purrer:2019jcp,Hu:2022rjq,Dhani:2024jja,Kapil:2024zdn,Payne:2022spz,Romero-Shaw:2022fbf,Liu:2023emk,Mishra:2025dpa,Rao:2025poe,Keitel:2024brp,Gupta:2024gun,Pang:2018hjb,Bhat:2022amc,Narayan:2023vhm,Hu:2022bji,Mishra:2023vzo,Wright:2024mco,Narayan:2024rat,Kopty:2026fnp}.
For example, the event GW231123 \cite{LIGOScientific:2025rsn} has inspired various studies examining its exceptional properties.
Different state-of-the-art waveform models disagree on its properties \cite{LIGOScientific:2025rsn,Bini:2026kwz}.
Meanwhile, alternative interpretations of the event range from \ac{GW} signals contaminated by glitches to cosmic strings \cite{Ray:2025rtt,DeLuca:2025fln,Cuceu:2025fzi,Ray:2025rtt}.
GW231123 has also been studied under the gravitational lensing hypothesis with a variety of different lens models, finding mixed results on the significance of the lensing hypothesis \cite{LIGOScientific:2025cwb,Chan:2025kyu,Goyal:2025eqo,Hu:2025lhv,Shan:2025dcd,Liu:2026kdc,Barsode:2026bcs,Chakraborty:2025pxt}.
Reported significances range from $\sim 2-4\sigma$ \cite{Chan:2025kyu,Shan:2025dcd,Liu:2026kdc,Barsode:2026bcs}, while some have shown that more flexible models could also explain the event well \cite{Chakraborty:2025pxt,Hegde:2026anm,Cuceu:2026har}.

When there are multiple hypotheses, Bayesian statistics is a powerful tool for ranking them.
Under the Bayesian paradigm, the prior distribution of the model parameters and the prior odds are a part of the model.
Therefore, for a faithful comparison between hypotheses, these priors have to be specified in the analysis.
While sometimes arbitrary, priors can be motivated from astrophysical considerations.
For example, for the lensing hypothesis of GW231123, Cheung et al. \cite{Cheung:2026pky} included astrophysical priors on the lens model for the case of isolated lenses, finding GW231123 unlikely to have been lensed by \ac{DM} halos in both \ac{CDM} and \ac{SIDM} scenarios.

In fact, examining the astrophysical rates of a certain hypothesis like \ac{GW} lensing would be useful not only for quantifying the prior for Bayesian analysis, but also for forecasting the detectability of such phenomena.
Therefore, we are motivated to study the astrophysical rates of \ac{GW} lensing by subhalos embedded in a larger host halo, a scenario not studied in ref.~\cite{Cheung:2026pky}.

Gravitational lensing has long been used as a powerful probe of non-luminous matter \cite{Bartelmann:2010fz,Vegetti:2023mgp,Clowe:2006eq,Mao:1997ek,Dalal:2001fq,Xu:2014dda,Vegetti:2012mc,Hezaveh:2016ltk,Gilman:2019nap,Nierenberg:2023tvi,Keeley:2024brx,Gilman:2025fhy,Gannon:2025nhr,Schechter:2002dm}.
While electromagnetic observations of the universe across decades of different scales have provided evidence for a phenomenological cosmological model in which most of the matter in the universe is both cold and collisionless \cite{Planck:2018vyg,Bertone:2018krk}, recent lensing observations hint at inconsistencies with the standard \ac{CDM} paradigm \cite{Minor:2020hic,Natarajan:2026ztd,Dutra:2024qac,Gilman:2026qgr,Gilman:2026wul}.
In this paper, we use \ac{CDM} as shorthand for collisionless \ac{CDM}, as opposed to \ac{SIDM}.

Although rare, the gravitational lensing of transient phenomena offers further insight into the lensing substructure from the time delays of the images \cite{Kelly:2014mwa,Millon:2020xab,Keeton:2008gq,Liao:2018ofi,Oguri:2019fix}, and the lensing of \acp{GW} has emerged as an attractive potential probe of lens substructure due to its sensitivity to \ac{WO} \cite{Tambalo:2022wlm,Cheung:2024ugg,Caliskan:2023zqm,Brando:2024inp,Fairbairn:2022xln,Vujeva:2025nwg,Vujeva:2026dum,Leung:2023lmq,Takahashi:2003ix}.
The diffraction of waves in the frequency band of ground-based detectors ($10-1000$ Hz) is sensitive to much smaller length scales than typical electromagnetic sources, down to lens masses of $\sim100~\Msun$ \cite{Ulmer:1994ij,Takahashi:2003ix,Leung:2023lmq}.
In general, deviations from \ac{CDM} are expected to be the most pronounced at small scales, and their characterization thus enables tests of the particle theory of \ac{DM} \cite{Bullock:2017xww,Zavala:2019gpq,Tulin:2017ara,Adhikari:2022sbh,Nadler:2026waz}.
For example, the gravothermal core collapse of \ac{DM}-dominated halos and subhalos is a robust prediction of \ac{SIDM} theories \cite{Lynden-Bell:1968awc,Balberg:2002ue,Koda:2011yb,Outmezguine:2022bhq,Nadler:2025jwh}, which, once collapse is under way, drastically enlarges their Einstein radii and therefore the lensing optical depth \cite{Gilman:2021sdr,Cheung:2026pky,Mace:2026gxg,vandenBosch:2026apa}.

Thus, while the diffraction lensing of \acp{GW} from \ac{DM} constitutes both a prediction of general relativity and a probe of the particle nature of \ac{DM}, the astrophysical probability of such an event occurring must first be quantified.
Previous works have studied the rates of strong lensing by galaxies \cite{Biesiada:2014kwa,Ng:2017yiu,Li:2018prc,Oguri:2018muv,Xu:2021bfn,Wierda:2021upe,Yang:2021viz,Smith:2022vbp} and galaxy clusters \cite{Vujeva:2025kko,Shan:2026beq}, as well as the effects of substructure on the diffraction of \acp{GW}, including stellar fields \cite{Zumalacarregui:2026uqs,Meena:2022unp,Tambalo:2022plm,Cheung:2020okf,Mishra:2021xzz,Diego:2019lcd}, globular clusters and intermediate-mass black holes \cite{Vujeva:2026xfh}, and \ac{DM} subhalos \cite{Vujeva:2025nwg,Vujeva:2026dum,Thakore:2026waw,Swamy:2026ujz}.
These studies have found that compound lensing is generally rare with current ground-based detectors \cite{Vujeva:2025kko,Vujeva:2026xfh,Vujeva:2025nwg,Vujeva:2026dum,Shan:2026beq}, and the diffraction imprints of both point-mass and extended perturbers are generally weak, with mismatches rarely exceeding $1\%$ \cite{Meena:2022unp,Mishra:2021xzz,Shan:2026beq}.
Third-generation detectors will observe many more strongly lensed events \cite{ET:2025xjr,Evans:2023euw,Xu:2021bfn}, for which the statistics of compound lensing could discriminate between \ac{DM} models \cite{Vujeva:2026dum}.
In general, lensing effects from substructure are strengthened by the lensing potential of the host halo, especially at high magnifications near the host caustic \cite{Lo:2024wqm,Vujeva:2025nwg,Ezquiaga:2025gkd,Ji:2024ott}, and sources near the induced caustics of the embedded microlens can similarly have significantly diffracted waveforms \cite{Diego:2019lcd,Cheung:2020okf,Mishra:2021xzz,Meena:2022unp}.
This motivates the question of how often we can expect our strongly lensed events to also be lensed by \ac{DM} substructure, tying together two different astrophysically compelling questions.

In this paper, we estimate the rates and probabilities of compound lensing \cite{Chang:1979zz,An:2006bq,Schechter:2002dm} by \ac{DM} subhalos, which we define as the detectable lensing of an event by a subhalo conditional on its strong lensing by the host halo.
We consider both \ac{CDM} and \ac{SIDM} subhalos, the latter of which we split into a more realistic case in which $f_{\rm coll}=0.2$ of subhalos are collapsed and an optimistic case in which all subhalos are collapsed.
Recently, a similar appeared~\cite{Vujeva:2026dum} with which our rates are consistent within an order of magnitude.
Our study differs primarily in our lens population model, as well as our analytical or semi-analytical approach to calculations, including all lensing cross-sections and optical depths. We distinguish between the lensing phenomenology of minimum and saddle macro-images, and develop a perturbative approach to bounding the optical depth of detectable \ac{WO} effects.

Our main results are presented in \cref{tab:results}, which we summarize here:
\begin{itemize}
\item The probability of detectable compound lensing is small in all \ac{DM} scenarios that we consider. Probabilities are higher upon conditioning on detection with an O4 detector network, due to a bias towards higher host halo magnifications.
\item Overall compound lensing rates are dominated by the lensing of minimum macro-images. The compound lensing of minimum and saddle macro-images has significant qualitative differences.
\item Detectable wave optics distortions from individual subhalos constitute a negligible fraction of total compound lensing rates.
\item The detection of a compound lensed event is unlikely with O4 detector networks in any \ac{DM} scenario.
\item $\mathcal{O}(1)$ compound lensed events per year are expected with a \ac{3G} detector network in \ac{SIDM} scenarios, while the likelihood of detecting such an event in \ac{CDM} is marginal. Thus, the detection of just a few compound lensed events would provide strong evidence for \ac{SIDM} \cite{Vujeva:2026dum}.
\end{itemize}

The rest of the paper is organized as follows.
In \cref{sec:prelim}, we introduce the lensing theory used throughout this work, including our compound lens approximation. In \cref{sec:lens_models}, we describe the lens models used for the host halo and \ac{DM} subhalos as well as their \ac{GO} cross-sections. In \cref{sec:wo}, we summarize our \ac{WO} formalism. We describe the population models for our lenses and sources in \cref{sec:population}, and our formalism to compute compound lensing optical depths and rates in \cref{sec:rates}. 
Finally, we show our results and conclude in \cref{sec:results}.

\section{Theory} \label{sec:prelim}

\subsection{Lensing preliminaries}

Here, we give a brief overview of the relevant lensing theory. For a more pedagogical introduction to gravitational lensing, see e.g., \cite{Schneider:1992bmb,Kochanek:2004ua,Leung:2023lmq}.
In this paper, we will work in units where $G=c=1$, and adopt a Planck 2018 cosmology \cite{Planck:2018vyg} for all calculations. We follow the notation of refs. \cite{Zumalacarregui:2026uqs,Villarrubia-Rojo:2024xcj}.

Let $d_l$, $d_{ls}$, and $d_s$ be the angular diameter distances from the observer to the lens, from the lens to the source, and from the observer to the source, respectively.
In our work, the size of the lens $\xi_0$ is much smaller than the cosmological distances $d$ that it propagates across. 
We may then work in the thin-lens approximation, where the lens is projected onto a thin plane perpendicular to the line of sight, in which 2D lens plane position vectors $\vecxi$ are measured as displacements from the optical axis along the lens plane\footnote{In this paper, we will use ``lens plane'' and ``image plane'' interchangeably.}.
Similarly, we may define a source plane with source positions $\veceta$ perpendicular from the optical axis. 
It is convenient to work in dimensionless units scaled to the relevant mass and length scales of the problem; upon defining a characteristic length scale $\xi_0$ for the lens, we may then work with dimensionless quantities
\begin{align} \label{eq:xy_defn}
    \vecx \equiv \frac{\vecxi}{\xi_0}, \qquad \vecy &\equiv \frac{\veceta}{\eta_0}, \qquad \eta_0 \equiv \xi_0 \frac{d_s}{d_l}.
\end{align}
$\xi_0$ also fixes the mass scale
\begin{equation}
    M_{L_z} = \frac{\xi_0^2}{4d_{\rm eff}} (1+z_l)
\end{equation}
where $z_l$ is the lens redshift and $d_{\rm eff} \equiv d_l d_{ls} / d_s$. $M_{L_z}$ is referred to as the redshifted lens mass, and determines the scale of the time delay surface.
The dimensionless Fermat potential is given by the sum of the geometrical and lensing time delays
\begin{equation} \label{eq:fermat_potential}
\phi(\vecx, \vecy)=\frac{1}{2}|\vecx-\vecy|^2-\psi(\vecx)+\phi_0(\vecy),
\end{equation}
where $\phi_0(\vecy)$ absorbs any source-dependent phase terms. 
The time-delay surface is then given by $t_d(\vecx, \vecy) = 4M_{L_z} \phi(\vecx, \vecy)$.
In turn, this sets the dimensionless frequency
\begin{equation}
    w \equiv 8 \pi M_{L_z} f
\end{equation}
such that $2 \pi f t_d(\vecx, \vecy) = w \phi(\vecx, \vecy)$.
The Fresnel integral is then written in terms of dimensionless quantities as
\begin{equation} \label{eq:fresnel}
F(w, \vecy)=\frac{w}{2 \pi i} \int \di^2 \vecx \, \exp [i w \phi(\vecx, \vecy)].
\end{equation}
The Fresnel integral calculates the amplification factor $F$, which describes frequency-dependent modulations induced by gravitational lensing.
It describes the ratio between the lensed $\tilde h$ and unlensed $h$ waveforms in frequency space,
\begin{equation}
    F(f) = \tilde h(f) / h(f).
\end{equation}

In the high-frequency limit, the stationary phase approximation may be employed to evaluate the Fresnel integral.
Explicitly, this is done by expanding each stationary point $\vecx_m$ satisfying $\nabla \phi(\vecx_m, \vecy) = 0$ to quadratic order
\begin{equation} \label{eq:phi_expand}
    \phi(\vecx, \vecy) \approx \phi(\vecx_m, \vecy) + \frac{1}{2}(\vecx - \vecx_m)^T(I - \Gamma(\vecx_m))(\vecx - \vecx_m)
\end{equation}
where $I$ is the identity matrix, and 
\begin{equation}
    \Gamma_{\alpha \beta}(\vecx) \equiv \partial_\alpha \partial_\beta \psi(\vecx)
\end{equation}
is the tidal matrix, defined as the Hessian of the lensing potential. 
Then, the stationary phase approximation is employed by evaluating the Fresnel integral at the stationary points and assuming that the integrand oscillates rapidly away from the stationary points, such that only the stationary points contribute to the integral.
The result is \ac{GO}, a coherent sum of images $j$ corresponding to the stationary points of the Fermat potential:
\begin{equation} \label{eq:fresnel_GO}
F(w, \vecy) \approx \sum_j \left|\mu_j\right|^{1 / 2} \exp \left[i w \phi(\vecx_j, \vecy)- i \pi n_j \right]
\end{equation}
where $n_j$ is called the Morse index of image $j$, and 
\begin{align}
    \mu_j &= \left[ \det A(\vecx_j) \right]^{-1} \\
    A(\vecx) &= I - \Gamma(\vecx) .
\end{align}

The \ac{GO} images are stationary points of the Fermat potential. From \cref{eq:fermat_potential}, they obey the lens equation
\begin{equation} \label{eq:lens}
    \vecy = \vecx - \bm{\alpha}(\vecx)
\end{equation}
where 
\begin{equation}
    \bm{\alpha}(\vecx) = \bm{\nabla} \psi(\vecx)
\end{equation}
is the deflection angle.
It then follows that
\begin{equation}
    A_{ab}(\vecx) \equiv \frac{\partial y_a}{\partial x_b} = \delta_{ab} - \Gamma_{ab}(\vecx)
\end{equation}
is the Jacobian matrix between the \ac{GO} lens plane image and source position, and therefore $\mu$ the magnification. We will use $\lambda_a$ to denote the eigenvalues of the Jacobian matrix $A$, with $\mu_{a} = \lambda_{a}^{-1}$ the corresponding eigenvalues of the magnification tensor $\bm\mu \equiv A^{-1}$.

The lensing potential $\psi$ is related to the projected surface density of the lens via the 2D Poisson equation
\begin{equation} \label{eq:poisson}
    \nabla^2\psi(\vecx) = 2 \kappa(\vecx)
\end{equation}
where
\begin{equation}
    \kappa(\vecx) \equiv \frac{\Sigma(\xi_0 \vecx)}{\Sigma_{\rm cr}}
\end{equation}
is the dimensionless surface density projected onto the image plane, normalized by the critical surface density
\begin{equation}
    \Sigma_{\rm cr} \equiv \frac{1}{4\pi d_{\rm eff}}.
\end{equation}
Following \cref{eq:poisson}, the trace of the tidal matrix is given by $2 \kappa$, and the tidal matrix can therefore be decomposed as
\begin{equation}
    \Gamma = \begin{pmatrix}
        \kappa + \gamma & 0 \\
        0 & \kappa - \gamma
    \end{pmatrix}
\end{equation}
in a coordinate system aligned with the eigenvectors of $\Gamma$.
Hence, $\kappa$ and $\gamma$ are known as the convergence and shear, respectively. 

In an axisymmetric lens, $\kappa$ and $\gamma$ depend only on the radial distance $x \equiv |\vecx|$. A useful quantity to define is the mean convergence
\begin{equation}
    \bar\kappa(\vecx) \equiv \frac{2}{x^2} \int_0^x \di x^\prime \, x^\prime \kappa(x^\prime)
\end{equation}
which is the mean dimensionless surface density of the circular area enclosed within $x$.
It can be shown that $\gamma = \bar\kappa - \kappa$, such that the tangential and radial components of the tidal matrix are given by
\begin{subequations} \label{eq:Gamma}
\begin{align}
    \Gamma_t(x) &= \bar\kappa(x)  \\
    \Gamma_r(x) &= 2\kappa(x) - \bar\kappa(x) 
\end{align}
\end{subequations}
and the Jacobian matrix therefore
\begin{subequations} \label{eq:lambda}
\begin{align}
    \lambda_t(x) &= 1 - \bar\kappa(x) \label{eq:lambda_t} \\
    \lambda_r(x) &= 1 + \bar\kappa(x) - 2 \kappa(x). \label{eq:lambda_r}
\end{align}
\end{subequations}

Strong lensing occurs when there are multiple solutions $\vecx_m$ to the lens equation for a given $\vecy$. New images are created or destroyed when $A(\vecx)$ becomes degenerate; the curves satisfying $\det A(\vecx) = 0$ are called critical curves, while the corresponding curves in the source plane are called caustics.
Critical curves are given by the roots of \cref{eq:lambda}. The contour along which the tangential and radial eigenvalue is zero are called the tangential and radial critical curve, respectively.

From \cref{eq:Gamma}, of special interest in an axisymmetric lens is the radius $x_E$ at which the enclosed mean surface density is unity
\begin{equation}
    \bar\kappa(x_E) = 1
\end{equation}
because it satisfies $\lambda_t(x_E)=0$, and thus marks the tangential critical curve $x=x_E$.
$x_E$ (or in physical units, $\xi_E = \xi_0 x_E$) is known as the Einstein radius of the lens.
Similarly, the radial critical curve is given by where $\lambda_r(x_{E, r})=0$, or equivalently
\begin{equation}
    2\kappa(x_{E, r}) - \bar\kappa(x_{E, r}) = 1.
\end{equation}
For a centrally concentrated lens with monotonically decreasing surface density with $x$, the tangential critical curve is always outside the radial critical curve, and thus $x_E$ bounds the strong lensing region in the lens plane.

\subsection{Compound lensing} \label{ssec:compound}

\begin{figure}[t]
    \centering
    \includegraphics[width=0.44\textwidth]{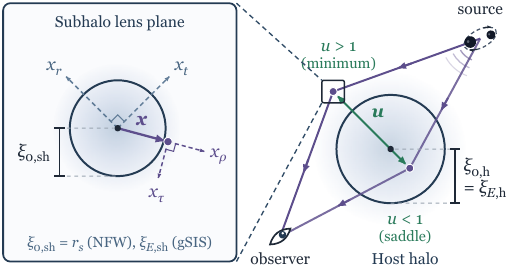}
    \vspace{1ex}
    \caption{\label{fig:notation} 
    A schematic of our compound lens setup. $\vecu$ denotes the image plane position relative to the host halo center scaled to $\xi_{0, \h}$, which we take to be the host SIS Einstein radius, while $\vecx$ denotes the position relative to the subhalo center in units of the subhalo scale $\xi_{0, \sh}$. The $t, r$ axes are aligned with the tangential and radial directions with respect to the host halo, while the $\tau, \rho$ axes are similarly defined with respect to the subhalo.}
\end{figure}

We are interested in studying a compound lens system composed of a diffuse subhalo embedded in the external potential of the host halo.
\cref{fig:notation} illustrates our setup.
This problem has two length scales, $\xi_{\h, 0}$ and $\xi_{\sh, 0}$, for the host halo and subhalo, respectively.
Let the position of the subhalo relative to the center of the host halo be denoted by $\vecu$, which is dimensionless and normalized to $\xi_{h, 0}$.
To study the lensing properties of the subhalo embedded in the host potential, we work in a dimensionless coordinate system $\vecx, \vecy$ centered on the subhalo and normalized to $\xi_{\sh, 0}$.
We will mostly work in a coordinate system $t, r$ defined as the tangential and radial directions with respect to the host halo center, and refer to the subhalo's tangential and radial eigen-directions with $\tau, \rho$.

If the subhalo is much smaller than its host, then the lensing potential of the host halo $\psi_\h(\vecx)$ varies slowly across the subhalo's lensing region, and we may approximate it by Taylor expanding to quadratic order around the subhalo:
\begin{equation} \label{eq:quad_psi}
    \psi_\h(\vecx; \vecu) \approx \psi_\h(\vecu) + \bm\alpha_\h(\vecu) \cdot \vecx + \frac{1}{2}\vecx^T \Gamma_\h(\vecu) \vecx
\end{equation}
where $\bm\alpha_\h$ and $\Gamma_\h$ are the deflection angle and tidal matrix of the host halo.
This is known as the quadrupole lens model \cite{Schneider:1992bmb}, and is a generalization of the well-known Chang-Refsdal compound lens system \cite{Chang:1979zz,An:2006bq} composed of a point mass embedded in an external perturber.

The first order effect of the external potential is to translate the source plane. This can be absorbed by redefining source plane coordinates $\vecy \to \vecy + \bm\alpha_\h(\vecu)$, such that $\vecy$ is measured from the source-plane position that would be deflected to the position of the subhalo in the lens plane. Then, up to an arbitrary phase, the Fermat potential can be written as
\begin{equation} \label{eq:fermat_compound}
    \phi(\vecx, \vecy; \vecu) = \frac{1}{2}|\vecx - \vecy|^2 - \frac{1}{2} \vecx^T \Gamma_\h(\vecu) \vecx - \psi_\sh(\vecx).
\end{equation}
The corresponding lens equation for this Fermat potential is
\begin{equation} \label{eq:quadrupole_lens_eq}
\vecy = [I - \Gamma_\h(\vecu)]\vecx - \bm\alpha_\sh(\vecx).
\end{equation}
Thus, we can treat \vecy as an effective source position which is then further deflected by the subhalo and the local lensing potential of the host halo.

For simplicity, we now assume that both the host halo and subhalo are spherically symmetric.
Using the fact that $\bm\alpha(\vecx) = \bar\kappa(x) \vecx$ for an axisymmetric lens, \cref{eq:quadrupole_lens_eq} yields the following Jacobian matrix
\begin{widetext}
\begin{equation} \label{eq:quadrupole_Aij}
A(\vecx; \vecu) = \left(\begin{array}{cc}
1-\bar{\kappa}(x)-\Gamma_{\mathrm{h}, t}(u)-\frac{x_t^2}{x} \bar{\kappa}^{\prime}(x) & -\frac{x_t x_r}{x} \bar{\kappa}^{\prime}(x) \\
-\frac{x_t x_r}{x} \bar{\kappa}^{\prime}(x) & 1-\bar{\kappa}(x)-\Gamma_{\mathrm{h}, r}(u)-\frac{x_r^2}{x} \bar{\kappa}^{\prime}(x)
\end{array}\right)
\end{equation}
\end{widetext}
in a coordinate system $\vecx = (x_t, x_r)$ defined with respect to the host halo.
One can check that \cref{eq:quadrupole_Aij} is equivalent to
\begin{equation} \label{eq:quadrupole_Aij_rot}
    A(\vecx; \vecu) = I - \Gamma_\h - R(\varphi) \Gamma_\sh R(\varphi)^T
\end{equation}
where the subhalo tidal matrix $\Gamma_\sh$ is diagonal in coordinates defined by its own eigen-directions $\tau, \rho$, the tangential and radial directions with respect to the subhalo; $R(\varphi)$ is the rotation matrix that rotates $\Gamma_\sh$ into the host halo's $t, r$ coordinates.

\subsubsection{Geometric optics cross-section}

When \ac{GO} is valid, we define compound lensing as the emergence of multiple images induced by the subhalo. In the source plane, this is the area bounded by its outermost caustic curve; multiple imaging occurs if and only if $\vecy$ falls within this region. 

We can solve for the critical curves by requiring $\det A = 0$.
In polar coordinates $(x_t, x_r) \to (x, \varphi)$, the critical curves must satisfy
\begin{equation} \label{eq:crit_curve_sincos}
\begin{split}
    0 = \det A = \,&(\lambda_{\h,t} - \bar\kappa)(\lambda_{\h,r} - \bar\kappa) \\
    &- x\bar\kappa'\left[(\lambda_{\h,t} - \bar\kappa)\sin^2\varphi + (\lambda_{\h,r} - \bar\kappa)\cos^2\varphi\right].
\end{split}
\end{equation}
or equivalently,
\begin{equation} \label{eq:crit_curve}
\cos ^2 \varphi=\frac{1-\bar{\kappa}(x)-\Gamma_{\mathrm{h}, t}(u)}{\Gamma_{\mathrm{h}, t}(u)-\Gamma_{\mathrm{h}, r}(u)}\left(\frac{1-\bar{\kappa}-\Gamma_{\mathrm{h}, r}(u)}{x \bar{\kappa}^{\prime}(x)}-1\right).
\end{equation}

This defines a new set of tangential and radial critical curves for the subhalo.
Note that this is different to the critical curves of an isolated subhalo, which are given by $\lambda_{\mathrm{sh}, \tau}(x)=0$, $\lambda_{\sh, \rho}(x)=0$, respectively.
In general, \cref{eq:crit_curve_sincos,eq:crit_curve} must be solved numerically, but we can estimate the size of the induced lensing region in the lens plane from the intersections of the critical curves with the axes.
That is, when $x$ is on one of the $t, r$ axes defined by the host halo, the polar axes of the subhalo and host halo align and the Jacobian of the compound lens in \cref{eq:quadrupole_Aij_rot} becomes diagonal.
The intersections of the critical curves with the $x_r$ axis are given by
\begin{equation} 
\begin{split}
    1 - \bar\kappa(x_r) = \lambda_{\sh,\tau}(x_r) &= 1 - \lambda_{\h,t}(u) \\
    1 + \bar\kappa(x_r) - 2 \kappa(x_r) = \lambda_{\sh,\rho}(x_r) &= 1 - \lambda_{\h,r}(u)
\end{split}
\label{eq:critical_xr}
\end{equation}
and similarly the intersections with the $x_t$ axis
\begin{equation}
\begin{split}
    1 - \bar\kappa(x_t) = \lambda_{\sh,\tau}(x_t) &= 1 - \lambda_{\mathrm{h}, r}(u) \\
    1 + \bar\kappa(x_t) - 2 \kappa(x_t) = \lambda_{\sh,\rho}(x_t) &= 1 - \lambda_{\mathrm{h}, t}(u).
\end{split}
\label{eq:critical_xt}
\end{equation}
\Cref{eq:critical_xr,eq:critical_xt} are the roots of \cref{eq:crit_curve}.
We will often use $\ell_c$ to refer to the length of the region bounded by the induced outer critical curve, such that $x=\ell_c$ with $c \in \{t, r \}$ satisfies one of \cref{eq:critical_xr,eq:critical_xt}.
In some cases, $\ell$ may differ from $x_E$ by multiple orders of magnitude.

The critical curves can be mapped to the caustic curves with the lens equation. A point $(x_t, x_r)$ in the image plane maps to
\begin{equation} \label{eq:caustic}
\begin{split}
    y_t &= \left[1 - \bar\kappa(x) - \Gamma_{\h, t}(u)\right]x_t \\
    y_r &= \left[1 - \bar\kappa(x) - \Gamma_{\h, r}(u)\right]x_r
\end{split}
\end{equation}
in the source plane.
The exact cross section is the source-plane area enclosed by the outermost caustic
\begin{equation} \label{eq:A_caustic}
    \mathcal{A} = \oint y_r\,\di y_t.
\end{equation}

In principle, even when the source position is outside of the region bounded by the outermost caustic, there could still be detectable lensing imprints due to \ac{WO}.
The cross-sections due to \ac{WO} imprints, which is larger than that of \ac{GO}, will be discussed later in \cref{sec:wo}.

\subsubsection{Characteristic time delay}

In general, the time delay between images of the subhalo will depend on the specific lens configuration.
It is nonetheless useful to have an estimate of the characteristic time delay scale of any given subhalo.

Consider the induced lensing region bounded by the critical curve, which has a characteristic length $\ell_c$ with $c \in \{t, r\}$ satisfying $\bar\kappa(\ell_r) = \lambda_{\h,t}$ and $\bar\kappa(\ell_t) = \lambda_{\h,r}$.
\ac{GO} images of the subhalo are then separated by $\Delta x \sim \ell_c$, for sources inside a caustic of size $\Delta y$.
Taking the difference in time $\Delta\phi = \phi_2 - \phi_1$ between two images, from Eq.~\eqref{eq:fermat_potential} we get $\nabla_{\vecy}\Delta\phi = -\Delta\vecx$, where $\Delta \vecx = \vecx_2 - \vecx_1$. The time delay between images is therefore $\Delta\phi \sim \Delta x\,\Delta y$.

The images are split along the critical direction, in which the Jacobian eigenvalue $\lambda_c = \lambda_{\h,c} - \bar\kappa$ vanishes on the critical curve.
For some image separation $\Delta x$ across the critical curve,
\begin{equation}
    |\Delta \lambda_c| \approx D \frac{\Delta x}{\ell_c}, \quad D \equiv \left|\frac{\di \bar\kappa}{\di \ln x}\right|_{x=\ell_c}
\end{equation}
and thus 
\begin{equation}
    \Delta y \approx |\lambda_c| \,\Delta x \sim D \,\ell_c /4
\end{equation}
for $\Delta x \sim \ell_c/2$. Thus, the caustic curve is compressed by a factor of $D$ in the critical direction relative to the critical curve, which we see in \cref{fig:caustics} for $D \approx \kappa_s$ for \ac{NFW} subhalos and $D = k\ell_c^{-k}$ for \ac{gSIS} subhalos.

The typical scale of the change in Fermat potential between images is therefore
\begin{equation}
    \Delta \phi \sim \frac{1}{8}D \,\ell_c^2,
\end{equation}
which corresponds to a time delay scale of the subhalo of
\begin{equation} \label{eq:delta_t_sh}
    \Delta t \sim \Delta t_\sh \equiv \frac{\xi_{0,\sh}^2}{d_{\rm eff}}(1+z_l)\,\frac{D\,\ell_c^2}{8},
\end{equation}
We will use this to estimate the order of the typical time delays expected for compound lensed images.

\subsubsection{Validity of the quadrupole lens model} 

The quadrupole lens model assumes that the lensing properties of the host halo are approximately constant across the induced lensing region of the subhalo, which breaks down for the largest subhalos near the host critical curve.
We study the validity of the quadrupole lens model at length in \cref{app:quad}, and summarize the main findings here.

As we will see in \cref{sec:lens_models}, the induced cross-sections of some subhalos diverge as $u \to 1$, indicating a breakdown of the quadrupole lens approximation.
A description of compound lensing close to the host critical curve requires a numerical treatment of the system, including the merging of the subhalo and host caustics.
We compare our compound lensing probabilities with a study simulating compound lensing by subhalos near the critical curve of the host halo~\cite{Vujeva:2025nwg}. 
We find that our near-critical compound lensing probability matches theirs at $\mu_{\max}\approx25$.
Therefore, we excise the annulus with $|\mu_\h| > 25$ from our compound lensing calculations.
Our rates and probabilities in \cref{tab:results} do not change significantly if we remove the excision, and we anticipate that an exact treatment of compound lensing near the host critical curve will also not change our rates by more than a factor of a few.

\section{Lens models} \label{sec:lens_models}

In this section, we introduce the lens models we use for the host halo and subhalo.
The radial profile of the subhalo is different from that of the host halo because it is \ac{DM} dominated, whereas baryonic feedback significantly alters the density profiles of galaxy and galaxy cluster sized lenses.
While the density profile of the subhalo at large radii can be significantly altered by the host halo via tidal stripping, the inner profile that governs lensing is largely unchanged \cite{Hayashi:2002qv,Kazantzidis:2003hb}, and we ignore the effects of tidal stripping in this calculation.

\subsection{SIS halo model}

We use the \ac{SIS} lens to model the host halo, which works well in approximating the lensing properties of galaxies and galaxy clusters.
The \ac{SIS} is given by a density profile
\begin{equation}
    \rho(r) = \frac{\sigma_v^2}{2\pi r^2}
\end{equation}
where $\sigma_v$ is the velocity dispersion.

The enclosed virial mass of the \ac{SIS} halo is given by
\begin{equation} \label{eq:Mvir_sigma}
    M_\h = \frac{4\sigma_v^3}{H(z_l)\sqrt{\Delta_c}}.
\end{equation}
Throughout this paper, all subhalo and halo masses will be virial masses with $\Delta_c=200$. 

It is customary to choose $\xi_{0, \h} = \xi_{E, \h}$, the Einstein radius of the halo:
\begin{equation} \label{eq:SIS_Einstein}
\xi_{E, \h} = 4\pi \sigma_v^2 d_{\rm eff}.
\end{equation}
In this dimensionless $x_t, x_r$ cooordinate system, the lensing properties of the \ac{SIS} lens are simple. The tidal matrix is given by
\begin{equation} \label{eq:gamma_h_SIS}
    \Gamma_{\mathrm{h}}(u)  = \begin{pmatrix}
        1/u & 0 \\
        0 & 0
    \end{pmatrix}.
\end{equation}
Thus, the external shear of the host halo is determined completely by the distance from the halo center with respect to the Einstein radius. 

Since we are interested in the rate of compound lensing, we can label the macro-images of the host halo by the parity of its Jacobian eigenvalues $\lambda_\h$. A minimum macro-image has $\lambda_{\h, t} > 0$, $\lambda_{\h, r} > 0$, a saddle image has $\lambda_{\h, t} < 0$, $\lambda_{\h, r} > 0$, located between the tangential and radial critical curves; and a maximum image has $\lambda_{\h, t} < 0$, $\lambda_{\h, r} < 0$, located inside the radial critical curve if it exists.

From \cref{eq:gamma_h_SIS}, a \ac{SIS} lens has only minimum and saddle macro-images, corresponding to $\Gamma_{\mathrm{h}, t} = 1/u < 1$ (outside critical curve) and $1/u > 1$ (inside critical curve), respectively. 
A more general host halo lens profile that deviates from spherical symmetry will also have a faint central maximum macro-image, which we do not consider in this work.
We will see that compound lensing rates are dominated by the lensing of minimum macro-images.

\subsection{NFW subhalo model} \label{ssec:NFW}

If \ac{DM} is cold, then \ac{DM} halos and subhalos are expected to follow the \ac{NFW} profile \cite{Navarro:1995iw,Navarro:1996gj}, which has the functional form
\begin{equation}
\rho(r)=\frac{\rho_s}{\left(r / r_{\mathrm{s}}\right)\left(1+r / r_{\mathrm{s}}\right)^2}
\end{equation}
with characteristic density $\rho_s$ and scale radius $r_s$.
We define the characteristic overdensity $\delta_c$ such that
\begin{equation} \label{eq:rho_s_defn}
    \rho_s \equiv \delta_{\rm c} \rho_{\mathrm{cr}}(z).
\end{equation}
where $\rho_{\mathrm{cr}}(z)$ is the critical density of the universe at redshift $z$.
One can then define the virial radius $r_{\Delta_c}$ as the radius at which the mean density enclosed within the halo is $\Delta_c\rho_{\mathrm{cr}}(z)$. The concentration parameter $c$ relates the scale and virial radii
\begin{equation}
    r_{\Delta_c} = c r_s
\end{equation}
and is related to $\delta_{\rm c}$ via
\begin{equation}
\delta_{\mathrm{c}}=\frac{\Delta_c}{3} \frac{c^3}{\ln (1+c)-c /(1+c)}.
\end{equation}
The enclosed virial mass is then given by
\begin{equation} \label{eq:virial_mass}
    M_{\sh} = 4\pi \rho_s r_s^3 \left[ \ln(1+c) - \frac{c}{1+c} \right].
\end{equation}

The lensing of an isolated \ac{NFW} profile was first presented by ref. \cite{Bartelmann:1996hq}; we follow the notation of ref. \cite{Kochanek:2004ua}. 
Instead of the Einstein radius, it is customary to choose $\xi_{0, \sh}=r_s$ as the characteristic radius.
The convergence is given by
\begin{equation}
\kappa(x)=\kappa_s f(x)
\end{equation}
where
\begin{equation}
\kappa_s=\frac{2 r_{\mathrm{s}} \rho_s}{\Sigma_{\mathrm{cr}}}
\end{equation}
is the characteristic (dimensionless) surface mass density and
\begin{align} 
    f(x)&\equiv\frac{1}{x^2-1}[1-\mathcal{F}(x)] \label{eq:NFW_f_defn} \\ 
    \mathcal{F}(x) &\equiv \begin{cases}
        \frac{\acosh(1/x)}{\sqrt{1-x^2}} & x < 1 \\
        1 & x=1 \\
        \frac{\acos(1/x)}{\sqrt{x^2-1}} &x > 1.
    \end{cases}
\end{align}
The mean convergence is given by
\begin{equation}
\bar{\kappa}(x)=\kappa_s h(x)
\end{equation}
where
\begin{equation} \label{eq:NFW_h_defn}
    h(x) \equiv \frac{2}{x^2} \left[\mathcal{F}(x) + \ln\left(\frac{x}{2}\right) \right].
\end{equation}

A key feature of the \ac{NFW} lens model is that the size of the lensing region is exponentially suppressed with $\kappa_s$. For $x \ll 1$,
\begin{equation} \label{eq:small_fx_hx}
    \begin{split}
    f(x) &\approx \ln \frac{2}{x} - 1 \\
    h(x) &\approx \ln \frac{2}{x} - \frac{1}{2}.
    \end{split}
\end{equation}
and therefore the Einstein radius
\begin{equation} \label{eq:NFW_Einstein}
\begin{split}
    x_E &\approx 2\exp\left(-\frac{1}{2} - \frac{1}{\kappa_s} \right) \\
    &\sim \mathcal{O}(\mathrm{e}^{-1/\kappa_s}).
\end{split}
\end{equation}
As we will see in \cref{sec:population} and \cref{fig:sh_population}, \ac{NFW} subhalos tend to be quite diffuse in the mass range we are considering, with $\kappa_s \lesssim 10^{-2}$ for the vast majority of subhalos, and reaching $\lesssim 0.1$ for the most massive subhalos \cite{Cheung:2026pky,Ishiyama:2020vao}.
This implies that the lensing region of an isolated \ac{NFW} subhalo can be tens or even hundreds of orders of magnitude smaller than its characteristic radius $r_s$.
Such a small scale is of course not realistic, and in reality the central cusp will be regularized at some small scale. It is nonetheless safe to conclude that the lensing region of an isolated \ac{NFW} subhalo can be very small.

\begin{figure*}[t]
    \centering
    \includegraphics[width=\textwidth]{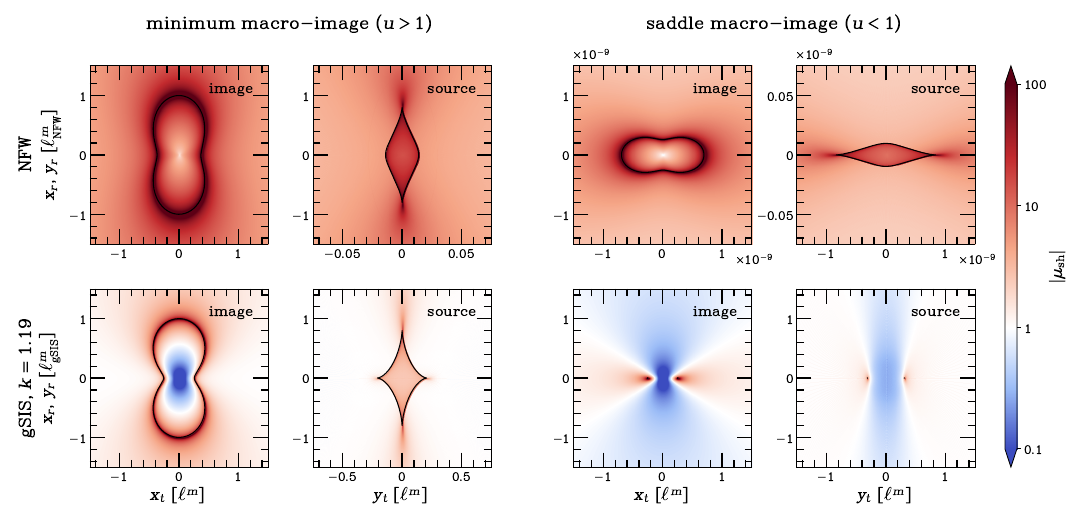} 
    \caption{\label{fig:caustics} 
    The critical curves and caustics of a $\kappa_s=0.04$ \ac{NFW} subhalo (top row) and the corresponding \ac{SIDM} collapsed subhalo (bottom row) embedded in a \ac{SIS} host halo. For a typical lens geometry $z_l=0.5$, $z_s=2$, this corresponds to a subhalo of mass $ 10^9~\Msun$ and $c=4$. At the same host halo magnification $|\mu_\h|=5$, the induced critical curves and caustics of subhalos outside the host-halo critical curve (left, minimum macro-images) and inside the host-halo critical curve (right, saddle macro-images) have different shapes and length scales. The coloring shows the magnification contributed by the subhalo, $|\mu_\sh| \equiv |\mu|/|\mu_\h|$; the source-plane plot shows the total magnification from all images. Coordinates are aligned with the tangential (abscissa) and radial (ordinate) directions with respect to the host halo, and units of length are the same for each row, which are the characteristic lengths of the induced lensing regions given in \cref{eq:ell_NFW,eq:ell_gSIS} for the respective subhalo lens models near minimum macro-images.
    Notice the different axis limits on each plot. The critical curves and caustics of the saddle \ac{gSIS} subhalo are too small to see in this figure.}
\end{figure*}

Next, we check to what extent the host halo can induce a larger lensing region for the \ac{NFW} subhalo.
From \cref{eq:crit_curve_sincos}, the critical curves satisfy
\begin{equation} \label{eq:NFW_detA_smallx}
\begin{split}
    0 = \,&(\lambda_{\h,t} - \bar\kappa)(\lambda_{\h,r} - \bar\kappa) \\
    &+ \kappa_s\left[(\lambda_{\h,t} - \bar\kappa)\sin^2\varphi + (\lambda_{\h,r} - \bar\kappa)\cos^2\varphi\right].
\end{split}
\end{equation}
\Cref{eq:NFW_detA_smallx} has two roots, which for $\kappa_s \ll 1$ are
\begin{subequations} \label{eq:NFW_crit_roots}
\begin{align}
    \bar\kappa(x) &= \lambda_{\h,t} + \kappa_s\cos^2\varphi \label{eq:NFW_crit_root_t} \\
    \bar\kappa(x) &= \lambda_{\h,r} + \kappa_s\sin^2\varphi \label{eq:NFW_crit_root_r}
\end{align}
\end{subequations}
corresponding to two induced critical curves.
Since $\bar\kappa > 0$, \cref{eq:NFW_crit_root_t} has a solution only for minimum macro-images, for which $\lambda_{\h,t} = 1 - 1/u > 0$, whereas \cref{eq:NFW_crit_root_r} has a solution for both minimum and saddle macro-images.
For the minimum macro-image, \cref{eq:NFW_crit_root_t} gives the outer critical curve
\begin{equation} \label{eq:NFW_crit_polar}
    x(\varphi) = \ell\,\mathrm{e}^{-\cos^2\varphi}
\end{equation}
where the length scale $\ell$ of the induced lensing region is given by
\begin{equation} \label{eq:ell_NFW}
\begin{split}
\ell = \ell^m_{\rm NFW} = 2 \exp \left(-\frac{1}{2}-\frac{u-1}{u \kappa_s}\right)
\end{split}
\end{equation}
for small $\ell$, using \cref{eq:small_fx_hx}.
\Cref{eq:caustic} then gives the caustic
\begin{equation} \label{eq:NFW_caustic}
\begin{split}
    y_t &= -\kappa_s\,x(\varphi)\cos^3\varphi \\
    y_r &= \frac{x(\varphi)}{u}\sin\varphi.
\end{split}
\end{equation}
which has the form of an astroid that is compressed along the $t$ axis by a factor of $\kappa_s$ compared to the critical curve.
The area enclosed by the caustic given in \cref{eq:A_caustic} can be evaluated in closed form:
\begin{equation} \label{eq:sigma_NFW}
\begin{split}
    \mathcal{A}^{m}_{\rm NFW}(u, \vectheta_\sh) &= \frac{\pi I_0(1)}{2}\,\frac{\kappa_s\ell^2}{ue}
\end{split}
\end{equation}
where $I_0$ is the modified Bessel function of the first kind.
Note that \cref{eq:ell_NFW} assumes $\ell \lesssim 1$, or equivalently, $(u-1)/u \approx 1/|\mu_\h| \gtrsim \kappa_s$.
This is valid for most, but not all, subhalos;
as we will see in see \cref{sec:population,fig:sh_population}, the largest subhalos have $\kappa_s \approx 10^{-1}$  and hence $|\mu_\h| \kappa_s$ reaches order unity for $|\mu_\h| \gtrsim 10$.
Thus, we always evaluate $\ell$ by solving \cref{eq:critical_xr} with the full expressions for $f(x)$ and $h(x)$.

For all other subhalos at saddle macro-images, we only have the inner critical curve in \cref{eq:NFW_crit_root_r}, which satisfies
\begin{equation} \label{eq:NFW_crit_polar_s}
    x(\varphi) = x_E\,\mathrm{e}^{-\sin^2\varphi}
\end{equation}
and encloses an area $\sim x_E^2$.
In contrast to the minimum macro-image, the critical curve is independent of $u$; the host halo does not enlarge the lensing region of a diffuse subhalo near a saddle macro-image.
Analogously to \cref{eq:sigma_NFW}, the area enclosed by the caustic is given by
\begin{equation} \label{eq:sigma_NFW_s}
\begin{split}
    \mathcal{A}^s_{\rm NFW}(u, \vectheta_\sh) &= \frac{\pi I_0(1)}{2}\,\frac{\kappa_s x_E^2}{ue} \\
    &\approx \frac{8\kappa_s}{u} \,\exp \left[-2\left(1+\frac{1}{\kappa_s}\right)\right] \\
    &\sim \kappa_s x_E^2
\end{split}
\end{equation}
which, as for isolated \ac{NFW} subhalos, is exponentially suppressed for $\kappa_s \ll 1$.
Such small length scales are inadequately described by \ac{GO}, but as we will discuss in \cref{sec:wo} and \cref{app:geo_vs_wave}, the length scales of the Einstein radii of \ac{NFW} subhalos are too small to be resolved by \acp{GW} with frequency $\sim 10-10^3$~Hz, so the \ac{WO} distortions are undetectable either.
Therefore, \ac{NFW} subhalos at minimum macro-images dominate the \ac{CDM} compound lensing cross-section.

The top row of \cref{fig:caustics} shows the critical curves and caustics of an \ac{NFW} subhalo at a minimum macro-image (left) and saddle macro-image (right), shown in units of $\ell^m_{\rm NFW}$ as defined in \cref{eq:ell_NFW} and aligned with the $(t, r)$ (abscissa, ordinate) axes with respect to the host halo.
Both subhalos have been placed as to have the same host magnification $|\mu_\h|=5$, but the minimum macro-image subhalo has induced critical curves and caustics that are a factor of $\sim10^9$ larger in length compared to that of the saddle macro-image.
They also have qualitatively different shapes; the caustics of subhalos with $u > 1$ are compressed in the tangential direction with respect to the host halo, while caustics of subhalos with $u < 1$ are compressed radially.

\subsection{SIDM collapsed subhalo lens model} \label{ssec:sidm_profile}

The entropy of a system consisting of self-gravitating particles with elastic collisions can increase without limit by transferring heat from the core to the diffuse envelope \cite{Lynden-Bell:1968awc}, leading to the runaway gravo-thermal collapse of the core. For dwarf-galaxy sized halos, this can occur on timescales significantly less than the age of the galaxy \cite{Balberg:2002ue}. The formation of a collapsed core can significantly boost the lensing cross-section of the subhalo \cite{Mace:2026gxg}, and hence we study the \ac{SIDM} collapsed halo as the most optimistic case for compound lensing by diffuse subhalos.

We follow the density profile model of \ac{SIDM} collapsed subhalos of ref. \cite{Cheung:2026pky}.
Through most of its lifetime the collapsing core evolves
self-similarly \cite{Balberg:2002ue,Koda:2011yb,Outmezguine:2022bhq,Mace:2026gxg}, retaining the profile
\begin{equation} \label{eq:sidm_profile}
    \rho(r) \approx \frac{\rho_c}{1 + (r/r_c)^{\alpha}\,(1 + r/r_{\rm out})^{3-\alpha}},
\end{equation}
with $\alpha \simeq 2.19$ and $r_{\rm out} \simeq 2.9\, r_s$. Here, $\rho_c$ and $r_c$ are the core density and radius, respectively, and $r_{\rm out}$ the outer radius.

While the exact fate of a gravo-thermally collapsed halo at the end point of the collapse is uncertain,
we assume that near the end point of collapse, $r_c \ll r \ll r_{\rm out}$ and \cref{eq:sidm_profile} reduces to a pure power law,
\begin{equation} \label{eq:gsis_profile}
    \rho(r) \approx \rho_c \left(\frac{r_c}{r}\right)^{k+1}, \qquad k \equiv \alpha - 1 \simeq 1.19.
\end{equation}
This may be recognized as the \ac{gSIS} lens model, where the \ac{SIS} lens model is recovered as the special case $k=1$.
Note that the profile is fixed by $k$ and the combination
\begin{equation}
    \zeta_c \equiv \rho_c r_c^{k+1}
\end{equation}
and hence only has two independent degrees of freedom.
As collapse proceeds, $r_c\to0$ and $\rho_c \to \infty$, but $\zeta_c$ remains finite \cite{Outmezguine:2022bhq}. $\zeta_c$ can be connected back to the properties of the progenitor \ac{NFW} subhalo $\rho_s$ and $r_s$ via
\begin{equation} \label{eq:zeta_c}
    \zeta_c = \rho_c r_c^{k+1} \simeq 0.28\, \rho_s r_s^{k+1}.
\end{equation}
This also allows us to match the \acp{SHMF} of \ac{NFW} and \ac{gSIS} subhalos using \crefrange{eq:rho_s_defn}{eq:virial_mass}.

Projecting \cref{eq:gsis_profile} onto the lens plane yields
\begin{equation}
    \Sigma(\xi) = \beta_k\, \rho_c r_c^{k+1}\, \xi^{-k},
\end{equation}
where
\begin{equation} \label{eq:beta_k}
    \beta_k = \sqrt{\pi}\,\frac{\Gamma(k/2)}{\Gamma\!\left((k+1)/2\right)}.
\end{equation}
We choose as our characteristic length scale the Einstein radius of the \ac{gSIS} lens
\begin{equation} \label{eq:xi0_gsis}
    \xi_{0, \sh} = \xi_{E, \sh} = \left(\frac{2\beta_k}{2-k}\frac{\rho_c r_c^{k+1}}{\Sigma_{\rm cr}}\right)^{1/k}.
\end{equation}
The convergence then takes the one-parameter form
\begin{equation} \label{eq:gsis_kappa}
    \kappa(x) = \frac{2-k}{2}\, x^{-k},
\end{equation}
and the mean convergence follows as
\begin{equation} \label{eq:gsis_kappabar}
    \bar\kappa(x) = x^{-k}.
\end{equation}
The eigenvalues of the subhalo Jacobian are then
\begin{align}
    \lambda_{t, \sh}(x) &= 1 - x^{-k}, \label{eq:gsis_lam1}\\
    \lambda_{r, \sh}(x) &= 1 + (k-1)\,x^{-k}. \label{eq:gsis_lam2}
\end{align}

We now examine again the induced critical curves for a subhalo at $u>1$ (minimum macro-image) and $u < 1$ (saddle macro-image).
The area enclosed by the caustic can be obtained with a single quadrature in $\varphi$. From \cref{eq:crit_curve}, the critical curve satisfies
\begin{equation} \label{eq:crit_curve_gsis}
    \cos^2\varphi = \frac{\left(u\,\bar\kappa(x)+1-u\right)\left(1+(k-1)\,\bar\kappa(x)\right)}{k\,\bar\kappa(x)}.
\end{equation}
At fixed $\varphi$, this is a quadratic in $\bar\kappa$:
\begin{align}
  0 &= u(k-1)\,\bar\kappa^2 + B\,\bar\kappa + (1-u) \label{eq:crit_quadratic} \\
    B &\equiv (k-1) + u(2-k) - k\cos^2\varphi
\end{align}
with roots
\begin{equation} \label{eq:s_of_phi}
    \bar\kappa_\pm(\varphi) = \frac{-B \pm \sqrt{B^2 - 4u(k-1)(1-u)}}{2u(k-1)},
\end{equation}
or equivalently,
\begin{equation} \label{eq:s_of_phi_stable}
\begin{split}
    \{\bar\kappa_+, \bar\kappa_-\} &= \left\{\frac{q}{u(k-1)}, \frac{1-u}{q} \right\} \\
    q &\equiv -\frac{1}{2}\left[B + \mathrm{sgn}(B)\sqrt{B^2 - 4u(k-1)(1-u)}\right],
\end{split}
\end{equation}
which is numerically stable as $|u-1| \to 0$.
Because $\bar\kappa(x)=x^{-k}$ is monotonic and invertible in closed form, this directly yields the critical curve $x(\varphi)$, and therefore the caustic curve and cross-section.

The morphology of the critical and caustic curves is distinct between the minimum and saddle macro-image images. 
The bottom row of \cref{fig:caustics} shows critical curves and caustics for the same subhalos as in the top row but in a \ac{SIDM} scenario in which the subhalo has gravothermally collapsed. 
While the critical curve and caustic of the \ac{gSIS} subhalo at the minimum macro-image has the familiar form of two connected lobes and an astroid, respectively, the saddle critical curve is composed of two disconnected lobes along the $t$-axis. This can be seen from the fact that \cref{eq:critical_xr} has no solution for $u<1$.
Indeed, there are always two real and positive solutions to \cref{eq:s_of_phi} for $u < 1$ provided that $|\varphi|$ is less than a critical $\varphi^*$, which satisfies
\begin{equation}
\cos\varphi^* = \frac{\sqrt{u}+\sqrt{(k-1)(1-u)}}{\sqrt{k}}.
\end{equation}
Each lobe intersects the $t$-axis twice, one of which is always at a distance $\ell^s_{\rm gSIS} = x_E=1$ from the subhalo center and corresponds to a cusp in the caustic.

On the other hand, minimum macro-images have only one positive, and hence physical, solution $\bar{\kappa}$ at any given $\varphi$.
This allows for a closed-form expression for the cross-section of the \ac{gSIS} compound lens with $u > 1$.
With $x = \bar\kappa_+^{-1/k}$, the length scale of the minimum-image induced critical curve is given by
\begin{equation} \label{eq:ell_gSIS}
    \ell^m_{\rm gSIS} = \mu_\h^{1/k}
\end{equation}
and \cref{eq:caustic} gives the caustic
\begin{equation} \label{eq:gsis_caustic}
\begin{split}
    y_t &= \left(1 - \frac{1}{u} - \bar\kappa_+(\varphi)\right)\bar\kappa_+(\varphi)^{-1/k}\cos\varphi \\
    y_r &= \left(1 - \bar\kappa_+(\varphi)\right)\bar\kappa_+(\varphi)^{-1/k}\sin\varphi,
\end{split}
\end{equation}
with $\bar\kappa_+(\varphi)$ given by the positive root of \cref{eq:s_of_phi}.
The dimensionless cross-section is then given by
\begin{equation} \label{eq:sigma_min_gsis}
    \mathcal{A}^m_{\rm gSIS}(u,k) = 4\int_0^{\pi/2} \di\varphi\; y_r\left|\frac{\di y_t}{\di\varphi}\right|.
\end{equation}

Compared to \ac{NFW} subhalos, \ac{gSIS} subhalos are much less sensitive to the magnification of the host halo, with $\ell$ scaling as $\mu_h^{1/k}$ rather than exponentially $\sim \exp(-1/\mu_h\kappa_s)$ like in Eq.~\eqref{eq:ell_NFW}. 
\ac{gSIS} subhalos also generally have much larger cross-sections, even at high magnifications.
At the fiducial lens geometry $z_s=2$, $z_l=0.5$, physical length scales corresponding to $\ell^m_{\rm NFW}$ and $\ell^m_{\rm gSIS}$ for the subhalos in \cref{fig:caustics} are $\approx 10$ and $\approx 400$ pc, respectively, and the cross-section for the \ac{gSIS} subhalo at the macro-image is larger by a factor of $\approx 10^4$ compared to the \ac{NFW} subhalo.

\section{Wave optics} \label{sec:wo}

\begin{figure}[t]
    \centering
    \includegraphics[width=0.49\textwidth]{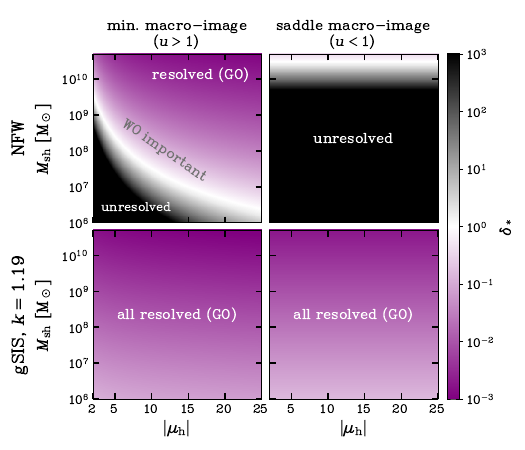}
    \caption{\label{fig:delta_star} 
    The wave optics parameter $\delta_*$ as a function of host halo magnification $|\mu_\h|$ and subhalo infall virial mass $M_\sh$, assuming the Diemer-Joyce median concentration-mass relation \cite{Diemer:2018vmz} and $z_l=0.5$, $z_s=2$.
    $\delta_*$ characterizes how well the Fresnel scale of the wave can resolve the induced lensing region of the subhalo, and therefore how important diffraction effects are.
    All quantities are evaluated at the reference frequency $f_0=90~$Hz.}
\end{figure}

Our detailed \ac{WO} treatment can be found in \cref{app:geo_vs_wave}. Here, we summarize the core ideas and conclusions.

Thus far, we have provided expressions for lensing cross-sections assuming \ac{GO}.
For smaller subhalos, the size of the critical region in the image plane can become smaller than the Fresnel scale of the wave, at which point \ac{GO} ceases to be an adequate description of lensing.
In this aspect, \ac{GW} lensing is unique from electromagnetic lensing because the wavelengths of \acs{LVK}-band \acp{GW} enable them to directly probe the length scales of \ac{DM} substructure.

The general idea is that at a sufficiently high impact parameter, the lensing is weak and can be treated perturbatively from the \ac{GO} solution. We expand the Fresnel integral in a series in $1/w$ and solve for the impact parameter $x$ at which a frequency-dependent correction to \ac{GO} reaches a mismatch threshold.
Thus, we can estimate a cross-section in which \ac{WO} is detectable without having to evaluate the Fresnel integral where analytical or perturbative treatments fail. 

For an isolated lens, deviations from \ac{GO} are controlled by the ratio of the Fresnel scale $x_F \equiv 1/\sqrt{w}$ to the lens size (i.e., the Einstein radius $x_E$).
For our compound lens, we show that the relevant length is instead the length scale of the induced lensing region $\ell$, which for \ac{NFW} and \ac{gSIS} minimum macro-images was given in \cref{eq:ell_NFW,eq:ell_gSIS} and for saddle macro-images is given by $\ell = x_E$. 
In particular, we show that \ac{WO} can be treated as a perturbation from \ac{GO} when the image is sufficiently far from the critical curve. That is, for $x \equiv \ell(1 + \delta)$ such that $\delta$ is the relative distance from the critical curve, the expansion in $1/w$ is asymptotic if $|\delta| > \delta_*$, for
\begin{equation} \label{eq:delta_star_main}
    \delta_{*} \approx
    \begin{cases}
        \dfrac{1}{\Lambda^{1/3}}\left(\dfrac{x_F}{\ell}\right)^{2/3} & \delta_{*} \ll 1 \\[2ex]
        \dfrac{x_F}{\ell}\left[\dfrac{2}{\Lambda \ln\left(2x_F^2/\Lambda\ell^2\right)}\right]^{1/2} & \delta_{*} \gg 1.
    \end{cases}
\end{equation}
Here, $\Lambda$ is a constant that depends on the subhalo profile. 
Because $\delta_*$ is a monotonic function of $(x_F/\ell)$, $\delta_*$ characterizes whether or not the induced lensing region of the subhalo can be resolved by the Fresnel scale of the wave.
Subhalos with $\delta_* \ll 1$ are well resolved, and the lensing can be approximated by \ac{GO} everywhere except for a small annulus around the critical curve.
On the other hand, \ac{WO} can significantly enlarge the lensing region for $\delta_* \sim 1$.
In \cref{app:wo_unresolved}, we also show that the \ac{WO} cross-section of these subhalos saturates at $\sim x_F^2$. We also show that the \ac{WO} diffraction becomes increasingly weak for large $\delta_*$ as the lensing region cannot be probed by the Fresnel scale.

\cref{fig:delta_star} shows $\delta_*$ as a function of the subhalo magnification $|\mu_\h|$ and the subhalo mass for both our \ac{NFW} and \ac{SIDM} collapsed subhalos, evaluated at $f_0=90$~Hz for a fixed fiducial lens geometry $z_s=2$, $z_l=0.5$.
At higher masses as well as high magnifications, more \ac{NFW} subhalos near minimum macro-images are resolved because $\ell^m_{\rm NFW}$ is extremely sensitive to $|\mu_\h|$, as seen in \cref{eq:ell_NFW}.
On the other hand, \ac{NFW} subhalos near saddle macro-images have induced lensing regions of size $\sim x_E$, and all except the largest subhalos are unresolved. 
On the other hand, all \ac{SIDM} collapsed subhalos that we consider have Einstein radii that are resolved in the \acs{LIGO} band, and therefore \ac{WO} are unimportant for these subhalos at all masses and host magnifications considered.

We now describe our perturbative \ac{WO} treatment and cross-section calcuation as follows.
For any subhalo, the amplification factor can be expanded as a Taylor series in $1/w$
\begin{equation} 
    F_j = F_{\rm{GO}, j} \left( 1 + \frac{i\mathcal{C}^{(1)}}{w} - \frac{\mathcal{C}^{(2)}}{w^2} + \ldots \right)
\end{equation}
which is asymptotic provided that the image is sufficiently far from the critical curve, $|\delta| > \delta_*$.
We can then solve for an impact parameter $\delta_C(\rho)$ such that the mismatch $1 - \mathcal{M}^2$ saturates the threshold
\begin{equation} \label{eq:mm_th_main}
    \rho^2\,(1 - \mathcal{M}^2) \geq 1,
\end{equation}
which is an optimistic threshold for a detectable deviation from the unlensed waveform, as we will discuss below.
Here, $\rho$ is the observed \ac{SNR} of the signal, including the magnification.
We evaluate the mismatch for a fixed fiducial \ac{BBH} waveform with the Advanced LIGO design \ac{PSD} \cite{LIGO-T0900288}, and maximize the match over amplitude, coalescence time, and phase, since we are interested in frequency-dependent modulations that are not degenerate with the \ac{GO} magnification of the host halo. 
Note that different choices of fiducial waveform and even detector \ac{PSD} (for ground-based observatories) will change only the frequency weighting of the mismatch, which would not change the computed mismatch by more than order unity.

For $\Delta(\rho) \equiv \max(\delta_*,  \delta_C(\rho)) \ll 1$, the \ac{WO} cross-section is given by mapping an annulus of the critical curve to the source plane and can be bounded by
\begin{equation} \label{eq:WO_xsec_main_small}
\mathcal{A}_{\rm WO}(\rho) \sim \Delta^2\mathcal{A}_{\rm GO}.
\end{equation}
That is, we take the source-plane cross-section to be the larger of the annuli bounding where the Taylor expansion is asymptotic and where there is a detectable distortion at a given \ac{SNR} as calculated by the expansion.
For general $\Delta$, we integrate the Jacobian for $\max(0, 1 - \delta) < x_j < 1 + \delta$ and generalize \cref{eq:WO_xsec_main_small} to
\begin{equation} \label{eq:WO_xsec_main}
\mathcal{A}_{\rm WO}(\rho) = 8G(\Delta)\,\mathcal{A}_{\rm GO}
\end{equation}
for a function $G(\Delta) \approx \Delta^2$ for $\Delta \ll 1$.

For subhalos with $\delta_* \gtrsim 1$, the region in which the Taylor expansion does not converge overestimates the \ac{WO} cross-section, because the failure of the Taylor series for $\delta_* \gtrsim 1$ becomes limited by the fact that the lensing potential is non-analytic at the center of the subhalo.
For these subhalos, we introduce a complementary expansion directly in the subhalo lensing potential valid for $\delta_* \gtrsim 1$, for which it is straightforward to evaluate at impact parameter $x=0$. 
This allows us to identify subhalos that are too small to satisfy the mismatch threshold \cref{eq:mm_th_main} even at $x=0$, whose cross-section we then set to $0$.

The final \ac{WO} cross-section we quote is taken by averaging over the observed \ac{SNR}, 
\begin{align}
    \mathcal{A}_{\rm WO} = \langle \mathcal{A}_{\rm WO}(\rho) \rangle_\rho
\end{align}
with the (lensed) \ac{SNR} distribution given by
\begin{equation}
    p(\rho | \mu) \propto \rho^{-4}
\end{equation}
with detection threshold $\rho \geq 12$.

Note that the mismatch threshold in \cref{eq:mm_th_main} is an optimistic heuristic for when \ac{WO} is detectable.
There are multiple ways one can define a detectability criteria.
For example, one can define it as when diffraction by a compound lens can be confidently identified, such that the waveform is better fit by a lensed waveform with $n$ extra degrees of freedom; in this case, the match should be maximized over the intrinsic parameters, in addition to the amplitude, coalescence time, and phase. Another definition may be for the diffraction to be sufficiently significant to cause biases in $n$ intrinsic parameters in parameter estimation, in which we only take the component of the mismatch that is parallel to the manifold of astrophysical waveforms spanned by the $n$ degrees of freedom. In both cases, the mismatch threshold should be set to a quantile of the $\chi^2$ distribution with $n$ degrees of freedom \cite{Toubiana:2024car}, which will be greater than $1$. We opt for the simpler, optimistic threshold in \cref{eq:mm_th_main} simply because the \ac{WO} cross-section is so small in comparison to the \ac{GO} cross-section that an upper bound suffices. This is also why we use the approximate upper bound in \cref{eq:WO_xsec_main}.

We will see that \ac{WO} does not contribute meaningfully to the compound lensing cross-section in any case. Although the \ac{NFW} subhalos with $\delta_* \sim 1$ have enlarged lensing cross sections due to \ac{WO}, these cross-sections are still much smaller than the \ac{GO} cross-section of larger subhalos, such that the correction from \ac{WO} to the total compound lensing probability is insignificant.
As seen in \cref{tab:results}, \ac{WO} does set the lensing cross-section for \ac{NFW} subhalos near saddle macro-images, but its contribution is several orders of magnitude below the \ac{GO} cross-section from \ac{NFW} subhalos near minimum macro-images, as we saw in \cref{tab:results}.
Overall, the lensing cross-section from \ac{WO} is small simply because the length scale at which it matters is set by the Fresnel scale, which is much smaller than the \ac{GO} cross-sections of the large subhalos which dominate the cross-section.

\section{Population models} \label{sec:population}

In this section, we describe the host halo (\S\ref{ssec:host_pop}), subhalo (\S\ref{ssec:sh_pop}), and \ac{GW} source (\S\ref{ssec:bbh_pop}) populations that we marginalize over in order to compute our compound lensing rates and probabilities.

\subsection{Host halos} \label{ssec:host_pop}

Because the density of subhalos is dependent on the mass of the host halo, we require a halo population model in order to marginalize over the host properties.
We can also use this halo model to self-consistently compute the rate of strong lensing by a halo, from which we can obtain a total rate of compound lensing.

A \ac{SIS} density profile is characterized by its velocity dispersion. Following ref. \cite{Oguri:2018muv}, we use the \ac{VDF} derived from the Sloan Digital Sky Survey \cite{2010MNRAS.404.2087B}
\begin{equation} \label{eq:vdf}
    \phi(\sigma_v) = \phi_*\left(\frac{\sigma_v}{\sigma_*}\right)^\alpha \exp\left[-\left(\frac{\sigma_v}{\sigma_*}\right)^\beta\right]\frac{\beta}{\Gamma(\alpha/\beta)\,\sigma_v},
\end{equation}
with $\phi_* = 2.099\times10^{-2}\,(h/0.7)^3$~Mpc$^{-3}$, $\sigma_* = 113.78$~km\,s$^{-1}$, $\alpha = 0.94$, $\beta = 1.85$, and $\Gamma$ is the gamma function. 
The dispersion velocity is then converted into a virial mass ($M_{200}$) via \cref{eq:Mvir_sigma}. The $90\%$ central interval of this \ac{VDF} yields host masses between $5 \cdot 10^{11} \lesssim M_\h/\Msun \lesssim 2 \cdot 10^{13}$.

\subsection{Subhalos} \label{ssec:sh_pop}

A subhalo population model is required in order to compute the optical depth. 
In particular, we need the differential surface density
\begin{equation}
    n(\vectheta_{\sh}) \equiv \frac{\di N}{\di \bm{\xi}^2 \, \di \vectheta_\sh}
\end{equation}
over image-plane area $\di \bm{\xi}^2$ and properties $\vectheta_\sh$ of the subhalo relevant for lensing.
For \ac{NFW} subhalos, we need the subhalo scale $r_s$ and $\kappa_s \propto \rho_s r_s$, which are fixed for a given subhalo virial mass $M_\sh$ and concentration $c$.
The corresponding \ac{SIDM} collapsed subhalos are given by matching the core radius and density via \cref{eq:zeta_c}. 
Thus, we take $\vectheta_\sh = (M_\sh, c)$; we require a \ac{SHMF}, a subhalo spatial distribution, and a concentration--mass relation for \ac{NFW} subhalos. 
 
$N$-body simulations as well as semi-analytic models with baryonic suppression find that the \ac{SHMF} is a power law, $\di N/\di M \propto M^{-\alpha}$ with $\alpha \simeq 1.9$ \cite{Springel:2008cc,Benson:2019jio}. 
Following ref. \cite{Gilman:2025fhy}, the projected \ac{SHMF} per unit area near the strong lensing region of the host halo is given by
\begin{equation} \label{eq:shmf}
    \frac{\di N}{\di^2 \xi \, \di M_\sh} = \frac{\Sigma_{\sh}}{M_0}\left(\frac{M_\sh}{M_0}\right)^{-\alpha} \mathcal{G}(M_{\rm h}, z_l),
\end{equation}
where $M_\sh$ is the infall mass of the subhalo (evaluated with respect to the critical density at the infall redshift), $M_0 = 10^8~\Msun$ is the pivot mass, $\Sigma_{\sh}$ is a constant that sets the normalization, and the evolution of the \ac{SHMF} with redshift and host halo mass is contained in $\mathcal{G}(M_{\rm h}, z_l)$.
An analytic fit of $\mathcal{G}(M_{\rm h}, z_l)$ calibrated on the semi-analytic model \texttt{galacticus} \cite{Benson:2010kx} is given by
\begin{equation} \label{eq:shmf_scaling}
    \log_{10}\mathcal{G}(M_\h, z) = k_1 \log_{10}\left(\frac{M_{\rm h}}{10^{13}\,\Msun}\right) + k_2 \log_{10}(z + 0.5),
\end{equation}
with $k_1 = 0.55$, $k_2 = 0.37$ \cite{Gannon:2025nhr}.

Following ref. \cite{Gilman:2025fhy}, we restrict the \ac{SHMF} to $M_\sh \in [10^6, 10^{10.7}]~\Msun$.
The upper limit is motivated both by the fact that massive subhalos are no longer \ac{DM} dominated and are usually visible in observations of the host lens.
Furthermore, baryonic physics is expected to become important when the stellar to virial mass reaches a ratio of $\sim10^{-4}$, which maps to a subhalo mass of $10^{10}~\Msun$  \cite{Bullock:2017xww,Fitts:2016usl,Tollet:2015gqa}, at which point core formation from supernovae feedback sharply decreases the lensing cross-section.
The \ac{SHMF} at low subhalo masses has large astrophysical uncertainties because it is relatively unconstrained by observations.
However, the lower truncation limit is of little importance, since lensing cross-sections scale faster than $(M_\sh)^{0.9}$ for both subhalo lens models, and therefore are dominated by higher mass subhalos.
We also saw in \cref{fig:delta_star} that \ac{NFW} subhalos below $\lesssim 10^7~\Msun$ cannot even be probed by the Fresnel scale of the \ac{GW} and can therefore be neglected in a lensing cross-section calculation.

Note that \cref{eq:shmf} does not depend on the position of the subhalo within the host halo.
Due to tidal disruptions near the center of the halo, the spatial distribution of subhalos is expected to be approximately uniform in volume in the region enclosed by an inner tidal radius of the halo, which is typically much smaller than the virial radius of the halo \cite{Jiang:2016yts}. For a centrally concentrated halo radial profile, this results in a projected spatial distribution that is approximately uniform in the strong lensing region \cite{Gilman:2019nap,Xu:2014dda}.

The normalization $\Sigma_\sh$ is the greatest source of astrophysical uncertainty.
We use the 95\% confidence interval measurement of $\Sigma_\sh$ based on the joint inference of lensing arcs, image positions, and flux ratio anomalies of 28 quadruply lensed quasars in JWST by ref. \cite{Gilman:2025fhy}, with 
\begin{equation} 
\log_{10} \left( \Sigma_\sh / \mathrm{kpc}^{-2} \right) = -0.57^{+0.42}_{-0.55}.
\end{equation}
This introduces roughly an order of magnitude of uncertainty to our compound lensing rates and probabilities.
Compared to expectations from \texttt{galacticus} and Symphony cosmological zoom-in simulations \cite{Nadler:2022dvo}, this measurement of $\Sigma_\sh$ is high, although not inconsistent within errors.

Note that both $\Sigma_\sh$ and the \ac{SHMF} in \cref{eq:shmf} are defined for the \textit{infall} mass and the lens redshift $z_l$; it gives the differential number density of subhalos that accrete onto the host halo for a distribution of $z_{\rm infall}$ and eventually appear near the Einstein radius in projection at $z_l$.
The bound mass of \ac{DM} subhalos at $z_l=0$ and at infall can differ significantly due to tidal interactions with the host galaxy \cite{Giocoli:2007uv,Du:2025xqi}. 
However, tidal stripping is primarily expected to affect the subhalo outside its tidal radius, which is well outside the Einstein radius of the subhalo. 
Thus, the inner density profile of the \ac{NFW} subhalo that is most important for lensing can be characterized by $\rho_s, r_s$ computed from the virial mass and concentration of the subhalo at infall $c$.
The virial mass $M_\sh$ can be taken to be an effective \ac{NFW} mass equal to the bound mass of the subhalo at infall.

Next, we take $c$ to be log-normally distributed with a scatter of $\sigma_{\log_{10} c} = 0.2$ dex \cite{Wang:2020hpl}
\begin{equation} \label{eq:c_lognorm_scatter}
p(c|M_\sh, z_{\rm infall})
\propto
\frac{1}{c \, \sigma_{\log_{10} c}}
\exp\left[
-\frac{\log_{10}\left( \frac{c}{\bar c (M_\sh, z_{\rm infall})}\right)^2}
{2\sigma_{\log_{10} c}^2}
\right],
\end{equation}
with the median concentration at a given infall mass and redshift $\bar c(M_\sh, z_{\rm infall})$ given by the Diemer-Joyce concentration--mass relation \cite{Diemer:2018vmz} as implemented by \texttt{colossus} \cite{Diemer:2017bwl}.

Finally, we need to connect $z_{\rm infall}$ back to $z_l$.
It turns out that the lensing properties of subhalos are not strongly dependent on the infall redshift. For \ac{NFW} subhalos, the key lensing parameter is the characteristic convergence $\kappa_s$. In \cref{app:zinfall}, we use the subhalo tidal evolution model of ref. \cite{Du:2025xqi} to show that evaluating $\kappa_s$ for subhalos across $z_{\rm infall} \in [2, 6]$ gives a range of $\kappa_s$ that varies only by a factor of order unity. 
Therefore, we make the simplifying approximation of taking the subhalo infall redshift to be at a fixed $z_{\rm infall} = z_l + 3.4$ for a given lens redshift.

\begin{figure}[t]
    \centering
    \includegraphics[width=0.48\textwidth]{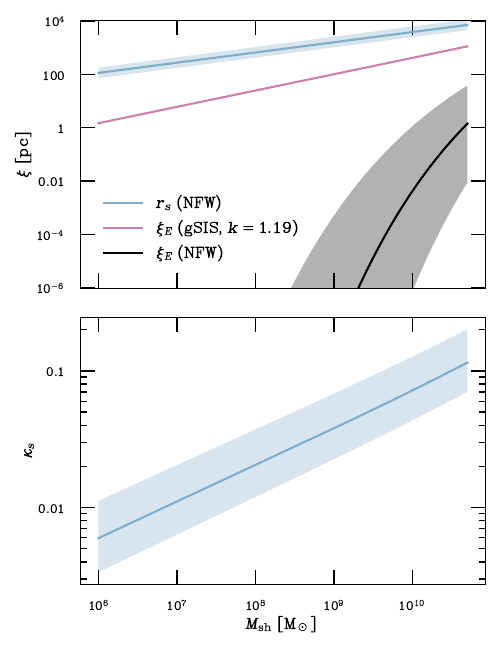}
    \caption{\label{fig:sh_population} Subhalo properties as a function of infall mass $M_\sh$ at $z_l = 0.5$ and $z_s = 2$. The solid line and bands show the median Diemer-Joyce concentration \cite{Diemer:2018vmz} and its 0.2 dex scatter. Top: \ac{NFW} scale radius $r_s$, \ac{gSIS} Einstein radius $\xi_E$, and the \ac{NFW}  Einstein radius. Bottom: the \ac{NFW} characteristic convergence $\kappa_s$.}
\end{figure}

\Cref{fig:sh_population} shows the resulting lensing properties for the subhalos in our population model for a fixed lens geometry $z_l=0.5$, $z_s=2$, with the shaded bands showing the 0.2 dex scatter in concentration from the concentration-mass relation in \cref{eq:c_lognorm_scatter}. 
While \ac{NFW} subhalos have sizes $r_s$ of order $10^2-10^4$ pc, the corresponding Einstein radii are many orders of magnitude below $r_s$; \ac{NFW} subhalos have negligible lensing cross-sections in isolation, as discussed in \cref{ssec:NFW}. 
In contrast, \ac{SIDM} collapsed subhalos have Einstein radii of order $1-100$ pc.
We also see that the characteristic convergence $\kappa_s$ of \ac{NFW} subhalos ranges from $10^{-3}-10^{-1}$ across the \ac{SHMF}, justifying the claim that $\kappa_s \ll 1$ and therefore $\ell \ll 1$ for nearly all subhalos at $|\mu_\h| < 10$. 

Putting everything together, the differential surface density as a function of our subhalo properties $c, M_\sh$ is given by
\begin{equation} \label{eq:n_final}
\begin{split}
    n(\vectheta_\sh) \equiv \frac{\di N}{\di \bm{\xi}^2 \di M_\sh}\;p(c|M_\sh, z_{\rm infall}=z_l+3.4)
\end{split}
\end{equation}
with the \ac{SHMF} and concentration distribution given by \cref{eq:shmf,eq:c_lognorm_scatter}, respectively.

To match the \ac{CDM} \ac{SHMF} to our \ac{SIDM} collapsed subhalos, we use \cref{eq:zeta_c} to match the \ac{NFW} progenitor's properties to the properties of the collapsed subhalo, from which we can compute the Einstein radius and other lensing properties of the subhalo.
We assume that the \ac{SHMF} is unaffected by \ac{DM} self-interactions.
Thus, the only free parameter is $f_{\rm coll}$, the fraction of subhalos that have collapsed at the lens redshift.

At $z=0$, $f_{\rm coll}$ can range from $\sim1- 10\%$ \cite{Gilman:2021sdr} to up to $\approx 80\%$ \cite{Nadler:2025jwh} if the subhalo collapse is assisted by the host halo, depending on the velocity-dependent cross-section of the \ac{DM} self-interaction. 
Recent work has also suggested that the lensing strength of \ac{SIDM} halos may \textit{decrease} at later stages despite the continued collapse of the inner subhalo, due to the emergence of a dense inner core inside an extended lower-density envelope \cite{vandenBosch:2026apa}. 
Furthermore,the normalization of the \ac{SHMF} may be suppressed by roughly a factor of two due to subhalo-host interactions in a \ac{SIDM} scenario, \cite{Nadler:2025jwh}, which we neglect.
In general, the dynamical evolution of subhalos in a \ac{SIDM} scenario is subject to large uncertainties, both on the computational modeling side and in the strong dependence of the lensing properties on the assumed \ac{DM} self-interaction model \cite{Gilman:2021sdr,vandenBosch:2026apa,Mace:2026gxg}.
Given these uncertainties, the scope of this work is to compute an optimistic order-of-magnitude estimate for possible \ac{SIDM} scenarios.
We will show results for two cases: a more realistic scenario in which a fraction $f_{\rm coll} = 0.2$ of subhalos are collapsed, and an optimistic scenario in which all subhalos are collapsed. 
Although the latter scenario is not expected to be realistic, it constitutes an upper bound on compound lensing rates across all possible \ac{SIDM} scenarios.

\subsection{Binary black holes} \label{ssec:bbh_pop}

A population model of the \ac{GW} sources is required to compute detector selection effects.
For simplicity, we will consider only \acp{BBH}, which constitute the majority of \ac{GW} sources.

The redshift distribution is usually given as a merger rate per source-frame comoving volume $\mathcal{R}(z_s)$ such that in the detector frame,
\begin{equation} \label{eq:ppop_z}
    p_\mathrm{pop}(z_s) \propto \frac{\di N}{\di z_s} = \frac{\mathcal{R}(z_s)}{1+z_s} \frac{\di V_c}{\di z} \bigg|_{z=z_s}.
\end{equation}
To model the merger rate, we use the Madau-Dickinson star-formation history \cite{Madau:2014bja}
\begin{equation} \label{eq:R_of_z}
    \mathcal{R}(z) = C\,\mathcal{R}_0\,\frac{(1+z)^\gamma}{1 + \left[(1+z)/(1+z_p)\right]^{\gamma+\kappa}}
\end{equation}
where $\mathcal{R}_0$ is the present-day merger rate and $C = 1 + (1+z_p)^{-\gamma-\kappa}$ is a normalization constant.
We adopt the posterior median value of $\mathcal{R}_0=18$~Gpc$^{-3}$\,yr$^{-1}$ and power-law exponent $\gamma = 3.04$ inferred from the Madau-Dickinson model of the GWTC-5 dataset \cite{LIGOScientific:2026ctl,ligo_scientific_collaboration_2026_20292639}.
$\kappa$ and $z_p$ govern the high-redshift source distribution, of which we have few constraints. Therefore, we adopt the cosmic star formation history measurements $\kappa = 3.6$, $z_p = 2.2$ by Madau and Fragos \cite{Madau:2016jbv}.

Similarly, we model the \ac{BBH} mass distribution with the default \textsc{Broken Power Law + 2 Peaks} model of the population analysis of the GWTC-5 dataset \cite{LIGOScientific:2026ctl}, and adopt the inferred posterior median values of the population parameters \cite{ligo_scientific_collaboration_2026_20292639}.

\section{Compound lensing rates} \label{sec:rates}

Finally, we outline how we compute the compound lensing rates and cross sections.
Recall that compound lensing is defined as strong lensing by the subhalo given strong lensing by the host halo. The compound lensing probability $p({\rm CL})$ is therefore a conditional probability, whose rates depend on strong lensing rates.

We compute strong lensing and compound lensing rates for two detector configurations:
\begin{itemize}
    \item We simulate an O4-like configuration for the current \ac{LVK} detector network. To do so, we use the O4a+O4b sensitivity estimates \cite{Essick:2025zed} provided in ref. \cite{ligo_scientific_collaboration_2026_19500064} to compute selection effects.
    \item We simulate a \ac{3G}-like detector network in which we assume that all the unlensed merging stellar-origin \acp{BBH} in the universe are detectable \cite{ET:2025xjr,Evans:2023euw,Wang:2021kzt,Pieroni:2022bbh}. This is equivalent to simply computing the intrinsic lensing rate of stellar-origin \acp{BBH} without selection effects.
\end{itemize}

Note that while we use the LIGO \ac{PSD} \cite{LIGO-T0900288} to compute mismatches from \ac{WO} effects (see \cref{app:geo_vs_wave}), this only affects the frequency weighting of the distortion, rather than the normalization. 
In addition to \ac{WO} contributing a near-negligible fraction of the compound lensing probability, the difference in mismatch from using a \ac{3G} \ac{PSD} in place of the LIGO \ac{PSD} is subdominant to astrophysical uncertainties in our population model and in our approximations to the \ac{WO} cross-section, which constitute an approximate upper bound.

In the following sections, we outline the formalism for computing intrinsic (\S\ref{ssec:intrinsic_CL}) and detection-weighted (\S\ref{ssec:obs_CL}) compound lensing probabilities, from which we compute strong and compound lensing rates (\S\ref{ssec:rates}).

\subsection{Intrinsic compound lensing probability} \label{ssec:intrinsic_CL}

Let $\vecu$ and $\vecv$ denote the lens plane and source plane dimensionless displacements from the center of the host halo, scaled to the host halo's characteristic radius
$\xi_{0, \h}$, which we take to be its Einstein radius. Note that these are the dimensionless lens and source plane coordinates as defined in \cref{eq:xy_defn}, but we use $\vecx$ and $\vecy$ for the coordinate system scaled by $\xi_{0, \sh}$ and measured from the position of the subhalo.

A subhalo with properties $\vectheta_\sh$ at $\vecu$ has an induced caustic, or equivalent detectable \ac{WO} lensing region, of angular area $\mathcal{A}(u, \vectheta_\sh)\,(\xi_{0,\sh}/d_l)^2$, located where the macro-image at $\vecu$ would be mapped by the host lens equation.
A source is compound lensed if it falls within at least one of these regions.
Therefore, for the total compound lensing probability, we take
\begin{equation}
    \mathcal{A} = \max(\mathcal{A}_{\rm WO}, \mathcal{A}_{\rm GO})
\end{equation}
for each subhalo. For \ac{WO} rates and probabilities, we use $\mathcal{A}_{\rm WO}$.

By assumption of the quadrupole lens, the induced lensing region of each subhalo is much smaller than the scale over which $u$ varies.
Thus, the mean number of caustic regions covering a source with macro-image at $u$ gives the optical depth
\begin{equation} \label{eq:tau_of_u}
\begin{split}
    \tau(u, \,&z_l, z_s, M_\h) = |\mu_\h(u)| \\
    &\times\int \di \vectheta_\sh \frac{\di N}{\di \bm{\xi}^2 \di \vectheta_\sh} \mathcal{A}(u, \vectheta_\sh) \,\xi_{0,\sh}^2(\vectheta_\sh)
\end{split}
\end{equation}
where the differential number density given in \cref{eq:n_final} is dependent on the lens geometry and $M_\h$.
The factor of $|\mu_\h|$ comes from the host Jacobian, which maps a source-plane area $\di^2\vecv$ to an image-plane area $\di^2\vecu = \di^2\vecv |\mu_\h(u)|$; the surface density of caustics in the source plane is therefore larger than that of subhalos in the lens plane by $|\mu_\h(u)|$.
For subhalos with independent positions, the number of caustics covering a source is Poisson distributed, so that the probability of compound lensing is
\begin{equation} \label{eq:p_cl_tau}
    p({\rm CL} | u, z_l, z_s, M_\h) = 1 - \mathrm{e}^{-\tau}.
\end{equation}

For a total compound lensing probability, we can marginalize over each of $u$, $z_l$, $z_s$, and $M_\h$.
First, the intrinsic distribution of $u$ results from mapping a uniform distribution of sources at positions $v$ to $u$ via the lens equation for the \ac{SIS} host halo
\begin{equation} \label{eq:u0_of_v}
    u^{\{m, s\}}(v) = 1 \pm v
\end{equation}
for minimum ($+$) and saddle ($-$) images. 
Conditioned on strong lensing by the host halo, the distribution of $v$ is uniform on the circular area with $0 < v < 1$, i.e., $p(v)=2v$.
The resulting distribution on $u$ is
\begin{equation} \label{eq:p_of_u}
    p(u) = \mp2(u-1) = 2|u-1|
\end{equation}
over the appropriate regions of support for the respective image branches. 
Because we impose a cut of $|\mu_\h| < 25$, minimum macro-images are restricted to $1.04 \lesssim u < 2$ and saddle macro-images are restricted to $0 < u \lesssim 0.96$, with \cref{eq:p_of_u} normalized accordingly.

Next, the probability that a source at $z_s$ is strongly lensed by a halo with dispersion velocity $\sigma_v$ at redshift $z_l$ is
\begin{equation}
    p(\mathrm{SL}, z_l, \sigma_v | z_s) = \frac{p(\sigma_v)}{4\pi} \frac{\pi \xi_{E, \h}^2}{d_l^2} \frac{\di N}{\di z}\bigg|_{z=z_l} 
\end{equation}
where $p(\sigma_v)$ is given by normalizing the \ac{VDF} in \cref{eq:vdf}. Marginalizing over the source redshift and assuming host lenses are distributed uniformly in comoving volume,
\begin{equation} \label{eq:p_hL_v}
    p(\mathrm{SL}, z_l, z_s, \sigma_v) \propto p_{\rm pop}(z_s)\,\frac{p(\sigma_v)}{4\pi} \frac{\pi \xi_{E, \h}^2}{d_l^2} \frac{\di V_c}{\di z}\bigg|_{z=z_l}
\end{equation}
where the intrinsic source-frame redshift distribution $p_{\rm pop}(z_s)$  was given by the population model in \cref{eq:ppop_z,eq:R_of_z}.  
\Cref{eq:SIS_Einstein} and Bayes' theorem then implies
\begin{equation} \label{eq:p_zl}
     p( z_l, z_s, \sigma_v |\, \mathrm{SL}) \propto p(\sigma_v) \sigma_v^4\,p_{\rm pop}(z_s)\,\left[\frac{d_{ls}(z_l, z_s)}{d_s(z_s)}\right]^2 \frac{\di V_c}{\di z}\bigg|_{z=z_l}.
\end{equation}
In terms of the host virial mass, this is
\begin{equation} \label{eq:p_zlM}
\begin{split}
    p( z_l, z_s, M_\h |\, \mathrm{SL}) \propto p&(\sigma_v(M_\h, z_l)) \frac{\sigma_v(M_\h, z_l)^5}{M_\h} \\ 
    & \times p_{\rm pop}(z_s)\,\left[\frac{d_{ls}(z_l, z_s)}{d_s(z_s)}\right]^2 \frac{\di V_c}{\di z}\bigg|_{z=z_l}.
\end{split}
\end{equation}

For a given image position $u$, the probability of compound lensing is given by marginalizing over \cref{eq:p_cl_tau}:
\begin{equation} \label{eq:p_CL_mu_int}
\begin{split} 
p({\rm CL} | u) = \int \, &\di z_l \, \di z_s \, \di M_\h \,p( z_l, z_s, M_\h |\, \mathrm{SL}) \\
& \times \left\{ 1-\exp\left[-\tau(u, z_l, z_s, M_\h)\right] \right\}.
\end{split}
\end{equation}
The compound lensing probability for a given image branch is therefore
\begin{equation} \label{eq:p_CL_int}
\begin{split} 
p^{\{m, s\}}({\rm CL}) \hspace{2.0cm}\\ =  \int_{\{m, s\}} \di u \, p(u) \int &\, \di z_l \, \di z_s \, \di M_\h \,p( z_l, z_s, M_\h |\, \mathrm{SL}) \\
& \times \left\{ 1-\exp\left[-\tau(u, z_l, z_s, M_\h)\right] \right\}
\end{split}
\end{equation}
for minimum and saddle macro-images, respectively.
For $p({\rm CL}) \ll 1$, the probability that there is compound lensing in either image branch is given by simply adding them together.

\begin{figure}[t]
    \centering
    \includegraphics[width=0.48\textwidth]{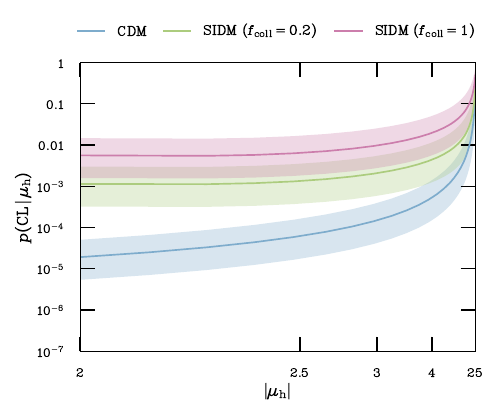}
    \caption{\label{fig:p_CL_mu} The probability of compound lensing at a given (minimum image) $|\mu_\h|$; the x-axis has been scaled to be uniform in the source-plane area, i.e., linear in $ v^2 = (|\mu_\h| -1)^{-2}$. Bands show the uncertainty in the subhalo surface density $\Sigma_\sh$. }
\end{figure}

As we saw in \cref{sec:lens_models}, the induced lensing properties of the subhalos is strongly dependent on its distance from the critical curve through the host halo magnification
\begin{equation}
    \mu_\h = \frac{u}{u-1}.
\end{equation}
Therefore, we will often use $\mu_\h$ to characterize the position of the subhalo.
\Cref{fig:p_CL_mu} shows the total compound lensing probability for a source at a given minimum image $|\mu_\h|$. 
As expected, the compound lensing probability is highly sensitive to $|\mu_\h|$, especially for \ac{NFW} subhalos, whose cross-sections we saw were exponentially sensitive to the host magnification.
In a \ac{CDM} scenario, the large majority of the compound lensing cross-section is contributed by subhalos close to the critical curve.

\subsection{Observed compound lensing probability} \label{ssec:obs_CL}

\Cref{eq:p_CL_int} gives the probability that a merging \ac{BBH} is strongly lensed by a \ac{DM} subhalo, conditioned on lensing by the subhalo's host halo.
If we are also interested in the probability that an \textit{observed} \ac{GW} is compound lensed, then we must also condition on the \ac{GW} being detected.
This affects not only the redshift distribution of strongly lensed sources $p(z_s)$, but also the distribution of macro-image positions $p(u)$, since the magnification of the macro-image affects how likely it is that the event was detected\footnote{Here, we make the simplifying approximation of ignoring the effect of the subhalo on the detectability of an image.}.
On the other hand, at fixed $z_s$, $p(z_l, M_\h|z_s,{\rm SL})$ is conditionally independent of the detectability of the \ac{GW}.

The host magnification (or equivalently, the subhalo position $u$) affects the detectability by boosting the optimal \ac{SNR} $\rho_{{\rm opt}} = \rho_{{\rm opt}, 0} \sqrt{|\mu_\h|}$, where $\rho_{{\rm opt}, 0}$ is the optimal \ac{SNR} of the unlensed waveform.
Thus, we are interested in the detection probability of a source at redshift $z_s$, or equivalently, $p({\rm det} | d_{L, s})$. Note that we use $d_{L, s}$ for the luminosity distance of the source, as opposed to $D$ for angular diameter distances.
To characterize the detectability of the source population, we also model the source-frame mass distribution $p_{\rm pop}(m_1, m_2)$ as described in \cref{ssec:bbh_pop}.

Formally, whether or not a source with parameters \veclam is detected is given by marginalizing over all noise realizations of data $\bm{d}$:
\begin{equation} \label{eq:pdet_integral}
    p(\mathrm{det} | \veclam) = \int_{\mathrm{det}} \di \bm{d}\,\mathcal{L}(\bm{d} | \veclam).
\end{equation}
In practice, \cref{eq:pdet_integral} is evaluated via Monte Carlo integration over an injection-recovery campaign of $N_{\rm draw}$ mock events \cite{2021RNAAS...5..220E,2018CQGra..35n5009T,Essick:2025zed}. 
Marginalized over the population distribution of \veclam, the Monte-Carlo integral is a reweighting of the draw distribution $p_{\rm draw}$,
\begin{equation}
    p_{\rm det} = \frac{1}{N_\mathrm{draw}} \sum_{i} \frac{p_\mathrm{pop}(\veclam_i)}{p_\mathrm{draw}(\veclam_i)} \, \Theta(\rho_{{\rm obs}, i} - 12).
\end{equation}
where $N_\mathrm{draw}$ is the total number of drawn injections, and $\Theta$ is the Heaviside step function; we threshold on an observed \ac{SNR} of $\rho_{{\rm obs}, i} \geq 12$.
To model the lensing rate for an O4-like detector network, we use the GWTC-5 O4a+O4b sensitivity injections \cite{ligo_scientific_collaboration_2026_19500064,Essick:2025zed} and define detection as an observed network \ac{SNR} $\rho_{\rm obs}\geq 12$.

To take into account lensing as well as to compute $p_{\rm det}$ at a fixed source distance, we take advantage of the fact that varying magnification and luminosity distance simply rescale the strain amplitude $h$. That is, the optimal network \ac{SNR} of the unlensed waveform $\rho_{\rm opt, 0} \propto |h| \propto 1 / d_{L, s}$, and lensing boosts the \ac{SNR} as 
\begin{equation}
    \rho_{\rm opt} = \sqrt{|\mu_\h|} \rho_{\rm opt, 0}
\end{equation}
such that a lensed waveform is at an effective luminosity distance
\begin{equation}
\tilde{d}_{L, s} \equiv  \frac{d_{L, s}(z_s)}{\sqrt{|\mu_\h|}} 
\end{equation}
at fixed detector-frame masses $m_{1d}, m_{2d}$.
We can then artifically place any injection $i$ at any $\tilde{d}_{L, s}$ by rescaling its optimal \ac{SNR} to
\begin{equation}
   \tilde{\rho}_{{\rm opt}, i} = \rho_{{\rm opt}, i} \frac{d_{L, i}}{\tilde{d}_{L, s}}.
\end{equation}
Then, because the detector noise is independent from the signal, the observed \ac{SNR} of this source becomes
\begin{equation} \label{eq:rescaled_obs_SNR}
    \tilde{\rho}_{{\rm obs}, i} = \rho_{{\rm opt}, i} \frac{d_{L, i}}{\tilde{d}_{L, s}} +(\rho_{{\rm obs}, i} - \rho_{{\rm opt}, i}).
\end{equation}

In practice, not all of the drawn signals are provided in the injection dataset. In particular, injections with $\rho_{\rm opt, 0} < 5$ are excluded. Therefore, we only include injections with $d_{L, i} \leq 1.5\,\tilde{d}_{L, s}$ in the Monte-Carlo sum such that the Monte-Carlo sample will have an effective cutoff at $\rho_{\rm opt} < 7.5$, in order to exclude the possibility of missing any low-\ac{SNR} signals that could become detectable with a rescaled \ac{SNR}. 
For any given $|\mu_\h|$ and source redshift $z_s$, the detection probability is computed with
\begin{widetext}
\begin{equation} \label{eq:pdet_estimator}
p_{\rm det}(|\mu_\h|, d_{L, s}) = \frac{1}{N_{\rm draw}} \sum_{i:\,d_{L,i}\le 1.5\tilde d_{L,s}} \frac{p_\mathrm{pop}(m_{1d, i}, m_{2d, i} | d_{L, s})}{p_\mathrm{draw}(m_{1d, i}, m_{2d, i})} \, \Theta(\tilde{\rho}_{{\rm obs}, i} - 12).
\end{equation}
\end{widetext}

The population model and the injection draw distribution both factor into a source-frame mass distribution and a redshift distribution. The resulting draw distribution of the detector-frame masses from which we need to reweight is given by the product distribution
\begin{equation} \label{eq:p_md}
\begin{split}
p_{\rm draw}&(m_{1d},m_{2d})\\    
&= \int_{0}^{z(1.5\tilde{d}_{L,s})} \di z\,
p_{\rm draw}\left(\frac{m_{1d}}{1+z},
\frac{m_{2d}}{1+z}\right)
\frac{p_{\rm draw}(z)}{(1+z)^2}.
\end{split}
\end{equation}
Here, the first $p_{\rm draw}$ in the integrand is the draw distribution of the source-frame masses, and the factor of $(1+z)^2$ comes from the Jacobian from the source-frame to detector-frame masses.
The appropriate population distribution of detector-frame masses to reweight to is conditioned at fixed $d_{L, s}$, which is given by
\begin{equation} 
p_\mathrm{pop}(m_{1d}, m_{2d} \,|\, d_{L, s}) = p_{\rm pop}\left(\frac{m_{1d}}{1+z_s},
\frac{m_{2d}}{1+z_s}\right) \frac{1}{(1+z_s)^2}.
\end{equation}

\begin{figure}[t]
    \centering
    \includegraphics[width=0.48\textwidth]{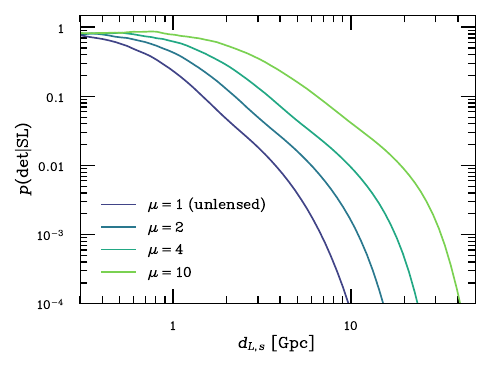}
    \caption{\label{fig:pdet} The probability of detecting an image strongly lensed by a host halo as a function of source luminosity distance for various values of the host magnification $\mu=|\mu_\h|$, assuming O4 sensitivities.}
\end{figure}

\Cref{fig:pdet} shows the detection probability as a function of $d_{L, s}$ and host magnification as computed by our estimator in \cref{eq:pdet_estimator}.
High magnification sources have a significantly enlarged detection volume; hence, selection effects bias host magnifications towards higher values.
This is important because, as seen in \cref{fig:p_CL_mu}, the probability of compound lensing is sensitive to the host magnification.

Given a detection probability, we can now write down a detection-weighted distribution for image branch $b \in \{m, s\}$ over $u$, $z_l$, $z_s$, and $M_\h$:
\begin{equation} \label{eq:p_uz}
\begin{split}
    p^b(u, z_l, z_s, M_\h | \mathrm{det}, \mathrm{SL}) \propto 2&\,|u-1| \, p( z_l, z_s, M_\h |\, \mathrm{SL}) \\
    & \times p_{\rm det}\left(|\mu_\h^b(u)|, d_{L, s} \right).
\end{split}
\end{equation}
where $p( z_l, z_s, M_\h |\, \mathrm{SL})$ was given in \cref{eq:p_zlM}.
One then marginalizes over these parameters as in \cref{eq:p_CL_int} to obtain $p^b({\rm CL} | {\rm det})$, the compound lensing probability conditioned upon the detection of an image of branch $b$.

\subsection{Total lensing rates} \label{ssec:rates}

$p({\rm CL})$ gives the fraction of strongly macro-lensed events that are also lensed by a \ac{DM} subhalo. To compute the total rate of lensing, we use our population model of sources to self-consistently compute the intrinsic and detected rates of events strongly lensed by the host halo, with or without additional lensing due to the subhalo.

From the previous section, selection effects depend on $u$ and $z_s$, which affect the magnification and strain amplitude of the signal.
For fixed $z_s$, the differential rate of strong lensing is given by marginalizing \cref{eq:p_hL_v} over $z_l$ and and $\sigma_v$:
\begin{equation}
\frac{\di N_{\rm SL}}{\di z_s} = \frac{\di N}{\di z_s}\,\frac{1}{4\pi} \int \di \sigma_v\,\phi(\sigma_v)\,\int\di z_l \frac{\pi \xi_{E, \h}^2}{d_l^2}\frac{\di V_c}{\di z}\bigg|_{z=z_l}
\end{equation}
where we have now included the normalizations from the source rate in \cref{eq:ppop_z} and the \ac{VDF} in \cref{eq:vdf}.
The intrinsic rate of strongly lensed events is then
\begin{equation}
    R_{\rm SL} = \int \di z_s\,\frac{\di N_{\rm SL}}{\di z_s}
\end{equation}
for each image branch, and the total rate of images being $2R_{\rm SL}$.
The rate of compound lensing for image branch $b$ is then $R_{\rm CL}^b = p^b({\rm CL})R_{\rm SL}$.

On the other hand, the differential rate of strongly-lensed detected events requires weighting by the detection probability $p_{\rm det}$ estimated in \cref{eq:pdet_estimator}. The detection rate of image branch $b$ is
\begin{equation}
    R_{\rm SL, det}^{b} = \int \di z_s\,\frac{\di N_{\rm SL}}{\di z_s}\int_b \di u\,2|u-1|\,p_{\rm det}\left(|\mu_\h^b(u)|, d_{L, s} \right),
\end{equation}
and the detected rate of image branch $b$ is again $R_{\rm CL, det}^b = p^b({\rm CL} | {\rm det}) \, R^b_{\rm SL, det}$.

\begin{table}[t]
    \centering
    \setlength{\tabcolsep}{7pt}
    \begin{tabular}{ccc}
    \toprule
     & & $R_{\rm SL}$ [yr$^{-1}$] \\
    \midrule
    \multirow[c]{3}{*}{O4} & minimum & \RSLallOfourMin \\
     & saddle & \RSLallOfourSad \\
     & total & \RSLallOfourTot \\
    \midrule
    \multirow[c]{3}{*}{3G} & minimum & \RSLallthreeGMin \\
     & saddle & \RSLallthreeGSad \\
     & total & \RSLallthreeGTot \\
    \bottomrule
    \end{tabular}
    \caption{\label{tab:R_SL} Rates of detected strongly lensed images.}
\end{table}

\Cref{tab:R_SL} shows our computed estimates of the rates of strong lensing for an O4 detector network as well as for our 3G-like scenario in which there are no selection effects. 
Our estimates are consistent with that of previous forecasts, with $\sim0.1-1$ lensed images per year for LVK at design sensitivity \cite{Li:2018prc,Oguri:2018muv,Xu:2021bfn,Wierda:2021upe,Yang:2021viz,Ng:2017yiu,LIGOScientific:2026ctl} and $\sim 10^2$ lensed images per year for \ac{3G} detector networks \cite{Li:2018prc,Oguri:2018muv,Yang:2021viz,Biesiada:2014kwa}.

\section{Results and Discussion} \label{sec:results}

\begin{figure*}[t]
    \centering
    \includegraphics[width=6in]{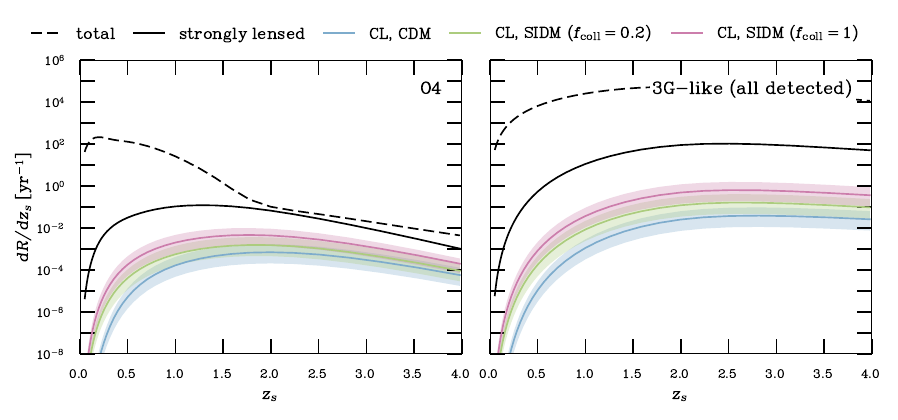}
    \caption{\label{fig:z_distribution} The differential compound lensing rate as a function of source redshift for an O4 (left) and 3G-like (right) detector networks, where the latter incorporates no selection effects. From top to bottom: we show the total detected event rate (dashed black), the detected strongly lensed event rate (solid black), and the detected compound lensed event rates (colored) for our different dark matter scenarios. The colored shading shows the astrophysical uncertainty in $\Sigma_\sh$, the subhalo surface number density.}
\end{figure*}

Our primary results are presented in \cref{tab:results}. 
Overall, the probability of compound lensing is small. Given the strong lensing rates in \cref{tab:R_SL}, a detection with O4 or even O5-like detector networks is unlikely. Even with a 3G-like detector network, assuming that all strongly lensed events are detected, a compound lensed event is expected only for \ac{SIDM} scenarios.
Therefore, the detection of such a compound lensed event would place strong constraints on the \ac{DM} model. 

\Cref{fig:z_distribution} shows the differential detected event rate, lensed detected event rate, and compound lensed detected event rate as a function of source redshift for both O4 and 3G-like detector networks. The compound lensing rate is in general a weakly $z_s$-dependent fraction of the strong lensing rate at each redshift. 
Consistent with previous strong lensing forecasts, most lensed events come from $z_s \approx 1-4$ in O4, while \ac{3G} detector networks significantly expand the detector horizon to high-redshift events \cite{Wierda:2021upe,Xu:2021bfn,Ng:2017yiu}.

\begin{figure*}[t]
    \centering
    \includegraphics[width=6in]{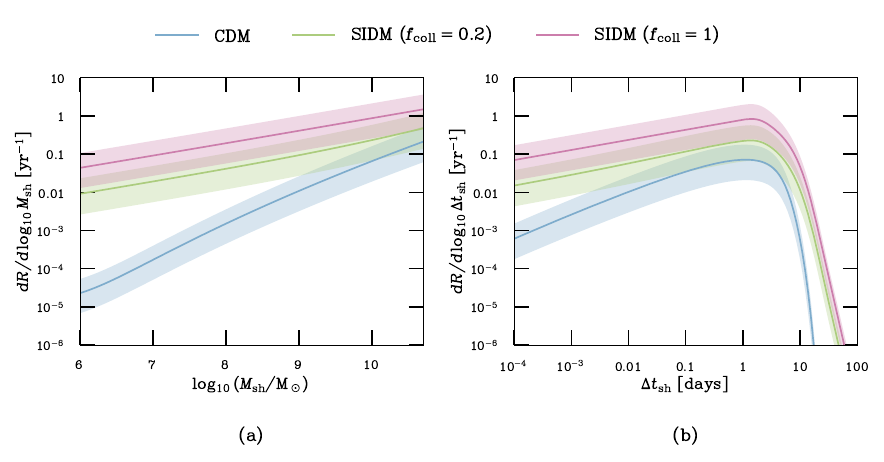}
    \caption{\label{fig:R_CL_Msh_dt} (a) The intrinsic differential compound lensing rate as a function of infall virial subhalo mass. Most of the probability density comes from the most massive subhalos. (b) The differential compound lensing rate as a function of the characteristic time delay $\Delta t_\sh$ of the subhalo as defined in \cref{eq:delta_t_sh}, marginalized over the lens geometry. Typical time delays between compound lensed images are on the order of a few hours to a day in all scenarios that we consider. Note that this should not be interpreted as a true probability distribution for the time delay between image pairs; $\Delta t_\sh$ is a characteristic scale that is a deterministic function of the subhalo's properties and lens geometry. For both plots, the detected differential rate with an O4 detector network is approximately the same, but lower by a factor of $\sim 10^3$.}
\end{figure*}

In general, the compound lensing rate is spread unevenly among subhalos with different properties. In \cref{fig:p_CL_mu}, we saw that the probability of compound lensing was higher for subhalos with higher host halo magnification, especially for \ac{NFW} subhalos. In \cref{tab:results}, we saw that compound lensing rates are dominated by the lensing of the minimum macro-image, rather than the saddle. 

We show that the compound lensing rate is also biased towards the most massive subhalos. \Cref{fig:R_CL_Msh_dt}a shows the intrinsic differential rate of compound lensing as a function of the subhalo infall virial mass $M_\sh$. Quantitatively, $\approx\fracMgtpCLthreeGTotCDM$~(\fracMgtpCLthreeGTotSIDMa) of the total probability comes from subhalos with $M_\sh > 10^9~\Msun$. Therefore, in the unlikely event of compound lensing by a \ac{DM} subhalo, the lens will likely be a massive subhalo at high host-halo magnification. 

Beyond compound lensing being astrophysically unlikely, the fact that most of the compound lensing probability comes from massive subhalos has additional implications for recent works interpreting GW231123 as diffracted or compound lensed \cite{Cheung:2026pky,Hu:2025lhv,Shan:2025dcd,Liu:2026kdc,Goyal:2025eqo,Chan:2025kyu}.
In general, the fact that the lensing probability is dominated by the lenses with the highest cross-sections 
also implies larger characteristic image separations and therefore larger time delays. \Cref{fig:R_CL_Msh_dt}b shows the differential rate of the time delay scale $\Delta t_\sh$ of the subhalo lens as defined in \cref{eq:delta_t_sh}.
Time delays between the images produced by the subhalo are typically of order hours to a day, which is much larger than a time delay of $\Delta t \lesssim 1~$s required for overlapping waveforms.
In particular, the lensing interpretation of GW231123 has inferred a time delay of $\approx 20-30$ ms \cite{Hu:2025lhv,Cheung:2026pky,Liu:2026kdc,Goyal:2025eqo,Chan:2025kyu},  which is small compared to the expected time delay.
A caveat to this result for \ac{SIDM} scenarios is that we assumed that $f_{\rm coll}$ is independent of mass; ref. \cite{Vujeva:2026dum} found a shorter time delay distribution for \ac{SIDM} subhalos in a model that preferentially collapses lower-mass subhalos.
Also, note that \cref{fig:R_CL_Msh_dt}b is a probability distribution on the characteristic time delay scale $\Delta t_\sh$ of the lens, not a probability distribution of the exact time delays.
Because $\Delta t_\sh$ is a deterministic function of the subhalo properties and lens geometry, it does not capture, e.g., the fact that a massive subhalo has a small probability of producing image pairs with small time delays.
The true time delay distribution will be a convolution of \cref{fig:R_CL_Msh_dt}b with a kernel encoding the time delay distribution of each lens.
Nonetheless, $\Delta t_\sh$ is sufficient to show that the typical time delay is much longer than the $\sim10^{-2}~\mathrm{s}$ timescale for overlapping images.

Furthermore, the massive subhalos which dominate the compound lensing rates are well-described by \ac{GO} in the \acs{LVK} band, and for those subhalos, significant diffraction of the \ac{GW} can only occur for sources in a thin annulus around the caustic. 
This is a tiny fraction of the cross-section for an already improbable event.
In general, \ac{WO} are only important for subhalos with lensing regions smaller than or comparable to the Fresnel scale, which are orders of magnitude smaller in cross-section than the massive subhalos which contribute the most to the compound lensing probability mass.
Therefore, although \ac{WO} is important for e.g., small \ac{NFW} subhalos near minimum macro-images and most of them near saddle macro-images, their contribution to the total compound lensing probability ends up being negligible.
The intrinsic rate of \ac{WO} compound lensing is only $\lesssim \WOpercthreeGCDM$~of the \ac{GO} rate in \ac{CDM} and $\lesssim \WOpercthreeGSIDMb$~of the \ac{GO} rate in \ac{SIDM}.
We conclude that standard \ac{GO} lensing searches are sufficient to find the vast majority of compound lensed events from subhalos, and that e.g., stochastic lens diffraction from stellar fields \cite{Shan:2026beq,Zumalacarregui:2026uqs} would likely be the dominant source of frequency-dependent distortions in strongly lensed events.

Finally, we end this section with a discussion of the limitations of our study.
First, there are large astrophysical uncertainties in many aspects of our population model, primary among them the subhalo surface density $\Sigma_\sh$, which sets the normalization of the \ac{SHMF} and introduces an order-of-magnitude uncertainty on our rates and probabilities in \cref{tab:results}.
Furthermore, because the compound lensing probability is dominated by the most massive (and therefore the most rare) subhalos, compound lensing rates are subject to Poisson fluctuations, and are sensitive to the upper truncation of the \ac{SHMF}. 
Thus, if baryonic feedback drives significant core formation at subhalo masses lower than $10^{10.7}~\Msun$, then our compound lensing rates and probabilities will be reduced.
Furthermore, in assuming a Madau-Dickinson star formation history, we also do not model Population III or primordial \acp{BBH}. A large rate of high-redshift \acp{BBH}, for example, could change the strong lensing rates in a 3G-like scenario.

We also use relatively simple models for both the host halo and \ac{SIDM} subhalos.
Although realistic galaxy lenses will not be perfectly axisymmetric, the \ac{SIS} lens model is sufficient to capture the main qualitative features of compound lensing, such as the strong dependence on the host magnification and the different compound lensing phenomenology for different macro-image types. 
Our \ac{SIDM} subhalo lens model is also a relatively simple phenomenological model of the gravothermal collapse of \ac{SIDM} subhalos. For example, we do not explicitly model the dynamical evolution of the density profile across cosmic time, which would require choosing a specific interaction cross-section.
We also do not model differences in the \ac{SHMF} in \ac{SIDM} compared to \ac{CDM}, which may be suppressed in a \ac{SIDM} scenario \cite{Nadler:2025jwh}.
Rather, our model is designed to capture the phenomenology of some fraction $f_{\rm coll}$ of subhalos being collapsed at a given lens redshift, whose lensing cross-sections are in general orders of magnitude above their uncollapsed counterparts.
The parameter $f_{\rm coll}$ therefore captures a range of possible \ac{SIDM} scenarios, with $f_{\rm coll}=1$ being the most optimistic possible scenario for compound lensing.

Finally, our analytic treatment of all lensing calculations has some limitations. 
We demonstrated that \ac{GO} is sufficient for the massive subhalos which dominate the lensing cross-section, and that perturbative expansions are sufficient to place upper bounds on \ac{WO} cross-sections.
Nonetheless, we are unable to treat sources that are very close to the critical curve of the host halo or subhalo.
We have excised subhalos with host halo magnification $|\mu_\h| > 25$ from this calculation, and our \ac{WO} cross-sections are bounded by the annulus of the caustic in which the Fresnel integral can no longer be treated perturbatively.
However, as discussed in detail in \cref{app:quad}, we expect the systematic error introduced by this excision to be below the astrophysical uncertainties discussed above.
Less than $1\%$ of the lensing cross-section of the host halo produces images with $|\mu_\h| > 25$, and our results are consistent with a numerical study of compound lensing near the critical curve in \ac{CDM} \cite{Vujeva:2025nwg}. 
Furthermore, it is only the O4 \ac{CDM} scenario, where compound lensing is the least likely to be detectable, that compound lensing rates change by more than a factor of order unity if we remove the cut.
The only result that we expect could change meaningfully upon a detailed numerical treatment of lensing near the host critical curve is the relative probability of \ac{WO} lensing, which we nevertheless expect to stay far below the probability of \ac{GO} lensing by massive subhalos, and which previous studies have shown is likely subdominant to stochastic lensing from stellar fields rather than individual massive perturbers \cite{Shan:2026beq}.
It is the hope of the authors that, in a thorough analytic treatment of this calculation, we have provided some transparency to qualitatively understanding the rich phenomenology of \ac{GW} lensing by \ac{DM} substructure.

\section{Acknowledgements}

We thank Jose María Ezquiaga, Luka Vujeva and Miguel Zumalacárregui for useful discussions.
A.Q.C. is supported by the Lowell Wood Endowed Fellowship of the Fannie and John Hertz foundation.
M.H.Y.C. is a Croucher Fellow supported by the Croucher Foundation, and a Member of the Institute for Advanced Study supported by an anonymous donor.
Claude Sonnet 5.5 and Opus 5.5 were used to assist in the software implementation of this work, and Gemini 4 Neon was used to assist in rendering \cref{fig:notation}.

\section*{Software Availability}

All code used to produce the data and figures for this work is made available on Github \cite{code}.

\bibliography{bib}

\appendix
\section{Validity of the quadrupole lens model}
\label{app:quad}

The quadrupole approximation assumes that the external lensing potential does
not change significantly over the size of the lensing region, which for the SIS
lens requires
\begin{equation}
  \frac{d}{du}\left|1-\frac{1}{u}\right|\frac{du}{dx}\,\ell
  = \frac{1}{u^2}\frac{\xi_{0,\rm sh}\,\ell}{\xi_{E,h}}
  \ \ll\ \left|1-\frac{1}{u}\right|,
  \label{eq:quad-cond}
\end{equation}
or equivalently
\begin{equation}
  \frac{\xi_{0,\rm sh}\,\ell(u,\theta_{\rm sh})}{\xi_{E,h}}
  \ \ll\ u\,|u-1|,
  \label{eq:quad-cond2}
\end{equation}
where $\ell$ is the size of the induced critical curve along the host halo's radial axis, along which its tidal field varies for subhalos near minimum macro-images.

Because of the exponential suppression of the Einstein radius of the NFW lens,
\cref{eq:quad-cond2} is trivially satisfied as long as
$\Delta u \equiv u-1 \gg \kappa_s$. Closer to the critical curve, substituting
\cref{eq:ell_NFW} yields the condition
\begin{equation}
  \frac{r_s}{\xi_{E, \h}} \ll\ \Delta u\, e^{\Delta u/\kappa_s}.
  \label{eq:nfw-cond}
\end{equation}
The equality in \cref{eq:nfw-cond} has the closed-form solution
\begin{equation}
   \Delta u_* = \kappa_s\, W\!\left(\frac{r_s}{\xi_{E, \h} \kappa_s}\right)
  \qquad (\mathrm{NFW},\ u>1),
  \label{eq:nfw-break}
\end{equation}
where $W$ is the Lambert $W$ function. 
For our population model, this factor is of order unity, and the quadrupole approximation fails at $\Delta u^* \sim \text{a few} \times \kappa_s \lesssim \mathcal{O}(10^{-1})$.

For the \ac{gSIS} lens model, the size of the induced critical curve of a minimum macro-image is given by \cref{eq:ell_gSIS}:
\begin{equation} \label{eq:SIDM_min_induced_xr}
    \ell_{r, \mathrm{gSIS}}^m = \left(1 - \frac{1}{u} \right)^{-1/k}.
\end{equation}
\cref{eq:quad-cond2} is therefore violated at
\begin{equation}
    \Delta u_* = \left(\frac{\xi_{E,\rm sh}}{\xi_{E,h}}\right)^{k/(k+1)} \approx \left( \frac{M_\sh}{M_\h} \right)^{1/3}
    \qquad(\mathrm{gSIS}, ~ u>1) \label{eq:gsis-break1}.
\end{equation}
making use of the fact that $k \approx 1$ for both the \ac{SIDM} collapsed subhalo and host halo, and that $\xi_{E} \propto M^{2/3}$ for a \ac{SIS} lens.

The quadrupole lens breaks down first for the heaviest subhalos.
A solution is to impose an excision near the critical curve, such that we compute the cross-section only up to a threshold
\begin{equation}
  \left| \frac{u}{u-1} \right| < \mu_{\max}.
  \label{eq:cut}
\end{equation}

Our estimate begins to be unreliable around $|\mu| \gtrsim 5$, where the total cross-section of the subhalos violating \cref{eq:quad-cond} reaches around half of the total cross-section.
For a less conservative bound on $\mu$, we compare our calculations to a numerical study.
The \ac{CDM} case was studied using simulations by ref. \cite{Vujeva:2025nwg}, which found a compound lensing multiple-imaging probability of $p(N_{\rm im} > 5 \mid |\mu_\h| > 25)\approx 2 \cdot 10^{-4}$\footnote{Note that there was a small discrepancy in calculating the subhalo properties at the infall and lens redshifts in this paper, which resulted in a factor of $\sim 3$ difference in results. This has since been updated in their recent paper \cite{Vujeva:2026dum}.} for images near the critical curve with $|\mu_\h| > 5$.
To compare our quadrupole lens analysis against their calculation, we repeat our \ac{CDM} analysis of the compound lensing probability with their population model and lens geometry, which uses a subhalo surface number density of $\Sigma_\sh \in [0.025, 0.075]~\mathrm{kpc}^{-2}$, a \ac{SHMF} truncated between $10^7-10^9~\Msun$, a host Einstein radius of $\xi_{E, \h} = 9.4~\mathrm{kpc}$ at redshift $z_l=0.5$, and a source at $z_s=2$.
Note that they use an elliptical \ac{SIS} lens model and a numerical prescription for drawing subhalos; we do not expect this to change our answer by more than a factor of order unity. 

\begin{figure}[t]
    \centering
    \includegraphics[width=0.48\textwidth]{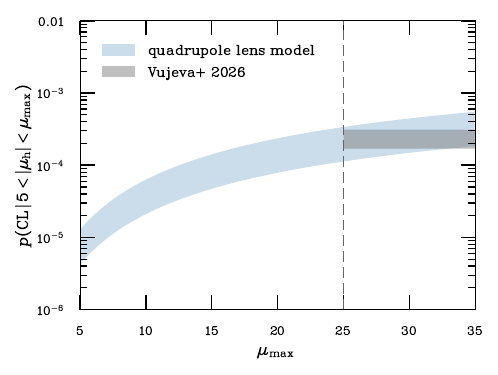}
    \caption{\label{fig:p_CL_mu_vujeva} Comparison of our quadrupole lens calculation for minimum macro-images near the host critical curve where our estimate begins to be unreliable, $p({\rm CL} \mid 5 < |\mu_\h| < \mu_{\max})$, against the computed $p({\rm CL} \mid \mu_\h > 25)$ from the numerical study of ref. \cite{Vujeva:2025nwg}, which we show as a horizontal gray band. For this calculation, we adopt their population model and lens geometry. Bands show the uncertainty in the subhalo surface number density $\Sigma_\sh \in [0.025, 0.075]~\mathrm{kpc}^{-2}$.}
\end{figure}

\Cref{fig:p_CL_mu_vujeva} shows the results of this comparison, with the shaded regions showing the uncertainty in $\Sigma_\sh$. 
We find that $\mu_{\max}=25$ is where the compound lensing probability in our unreliable region equals $p({\rm CL} \mid 5 < |\mu_\h| < mu_{\max})$ their inferred near-caustic compound lensing probability $p(N_{\rm im} > 5 \mid |\mu_\h| > 5)$. Thus, using $\mu_{\max} = 25$ is a reasonable choice for an excision.

Not imposing any kind of cut increases the total intrinsic probability of compound lensing by a factor of $\approx \pCLratioAllthreeGTotCDM$ for \ac{CDM} and  $\approx \pCLratioAllthreeGTotSIDMa$ for \ac{SIDM} ($f_{\rm coll}=0.2$), due to the greater sensitivity of \ac{NFW} subhalo cross-sections to the host magnification.
On the other hand, the detection-weighted probabilities increase by a factor of $\approx \pCLratioAllOfourTotCDM$ and $\approx \pCLratioAllOfourTotSIDMa$, as selection effects upweight high host magnifications.
We believe that this factor of $\approx \pCLratioAllOfourTotCDM$ for \ac{CDM} compound lensing rates is an overestimate, as our quadrupole lens formalism is unreliable at such high magnifications.
In any case, the rate of compound lensing with current detector networks is too small for detection in a \ac{CDM} scenario. Otherwise, the \ac{3G} and \ac{SIDM} rates and probabilities that we report in \cref{tab:results} and \cref{sec:results} may vary by a factor of order unity compared to a more detailed treatment of near-caustic compound lensing, but suffice for an approximate estimate.

\section{Geometric versus wave optics} \label{app:geo_vs_wave}

In this section, we derive the \ac{WO} cross-sections used in the main body to compute lensing probabilities.
Because we are solving for the impact parameters bounding the region in which the distortion is weakly detectable, we can solve for the cross-section perturbatively by expanding the Fresnel integral of the quadrupole lens in powers of the subhalo lensing potential.

This section is organized as follows. We introduce our mismatch criterion in \cref{app:wo_mismatch} and set up our expansion of the Fresnel integral in \cref{app:wo_setup}, which we express as a Taylor series in $1/w$ in \cref{app:taylor}. This series can be interpreted as a perturbation to \ac{GO}, and we study the asymptotic validity of the expansion in \cref{app:taylor_validity}. The $1/w$ expansion works poorly for small subhalos with induced lensing regions that are not resolved by the Fresnel scale, and we use the Born approximation to compute the \ac{WO} effects of those small subhalos in \cref{app:wo_unresolved}. We put everything together to derive expressions for approximate \ac{WO} cross-sections in \cref{app:wo_xsec}, which we use in the main body.

\subsection{Mismatch criterion}\label{app:wo_mismatch}

Denote the noise-weighted inner product of two waveforms $\tilde h_1(f)$ and $\tilde h_2(f)$ under detector power spectral density $S_n(f)$ as
\begin{equation} \label{eq:inner}
    (\tilde h_1|\tilde h_2) \equiv 4\,\mathrm{Re}\int_{f_{\rm low}}^{f_{\rm high}} \frac{\tilde h_1^*(f)\,\tilde h_2(f)}{S_n(f)}\,\di f.
\end{equation}
The \ac{SNR} of waveform $\tilde h$ is then $\rho = (\tilde h|\tilde h)^{1/2}$.

The image lensed by the subhalo may have a small distortion from its \ac{GO} waveform. Let $I$ denote the fractional change in the waveform induced by the subhalo, i.e.,
\begin{equation}
    \tilde h_{\rm L}(f) = \tilde h(f)\,(1+I)
\end{equation}
where $\tilde h$ is the \ac{GO} waveform in the absence of the subhalo, including the magnification and phase change.
The normalized match $\mathcal{M}$ maximized over parameters $\theta$ between these two waveforms is \cite{Lindblom:2008cm}
\begin{equation}
    \mathcal{M} \equiv \max_{\theta} \frac{(\tilde h | \tilde h(1+I))}{\sqrt{(\tilde h| \tilde h)(\tilde h+I|\tilde h+I)}}
\end{equation}
and for small $I$,
\begin{equation} \label{eq:mismatch_def}
\begin{split}
    1 - \mathcal{M}^2 \approx  \frac{(\tilde h I_\perp|\tilde h I_\perp)}{(\tilde h|\tilde h)},
\end{split}
\end{equation}
where $I_\perp$ is the part of $I$ that is orthogonal to $\partial \tilde h / \partial\theta$ for extrinsic or lens parameters $\theta$ that we maximize the match over.
Here, we maximize the match allowing the amplitude, the constant phase, and the arrival time to differ between images, as is done in a search for \ac{GO} lensed \acp{GW} \cite{LIGOScientific:2026ctl}.

We take a distortion to be detectable if
\begin{equation} \label{eq:det_criterion}
    \rho^2\,(1 - \mathcal{M}^2) > 1,
\end{equation}
that is, if the residual of the best fit without the subhalo has a \ac{SNR} above unity.
Here $\rho$ is the \ac{SNR} of the image.
Formally, a threshold of the form in \cref{eq:det_criterion} should be taken to be a quantile of $\chi^2_n$ for being able to distinguish fitting $n$ additional parameters from noise (e.g., a threshold of $4.6$ for $n=2$ additional degrees of freedom with 90\% confidence) \cite{Toubiana:2024car,Cheung:2026pky}.
Our threshold is therefore an optimistic upper bound on \ac{WO} detectability.

In the limit of small distortions, the \ac{SNR} is given by $\rho = \sqrt{|\mu_\h|} \rho_0$, where $\rho_0$ is the \ac{SNR} of the unlensed source and $\mu_\h$ the magnification from the host halo.
Because a source population uniform in comoving volume has detected \acp{SNR} distributed as $p(\rho_0) \propto \rho^{-4}_0$ \cite{Schutz:2011tw}, we average all cross sections over
\begin{equation} \label{eq:p_rho}
    p(\rho) = \frac{3\rho_{\min}^3}{\rho^4}, \qquad \rho \geq \rho_{\min} = 12,
\end{equation}
at fixed $\mu_\h$, or equivalently, fixed $u$.

We evaluate \cref{eq:mismatch_def} for the waveform of a nonspinning binary of detector-frame total mass $60\,\Msun$ and mass ratio $1.25$, with the \texttt{IMRPhenomD} waveform \cite{Khan:2015jqa} and the Advanced LIGO design \ac{PSD} \texttt{SimNoisePSDaLIGOZeroDetHighPower} \cite{LIGO-T0900288} as implemented in \texttt{lalsimulation} \cite{lalsuite,swiglal} for $f \in [20, 512]$~Hz.
The noise-weighted mean frequency of this signal is $f_0 = 90$~Hz.
Different choices of fiducial waveform change the mismatch by order unity.

Note that crossing the mismatch threshold as in \cref{eq:det_criterion} does not in general imply that a waveform would be missed by a matched-filter search.
The leading-order $1/f$ correction that we derive below, for example, is largely degenerate with the first post-Newtonian term of the waveform phase, and therefore would result primarily in a biased inference of the intrinsic parameters rather than lowered detectability.
A significant mismatch as in \cref{eq:det_criterion}, rather, can cause a lensing search pipeline that assumes \ac{GO} to fail to identify the two images as a pair of lensed images.

\subsection{Expansion of the quadrupole lens} \label{app:wo_setup}

In this section, we derive the leading order frequency-dependent correction to \ac{GO} in the amplification factor.
Recall that when making the stationary phase approximation, one expands the Fermat potential at each stationary point $j$ to second order as in \cref{eq:phi_expand}.
Let us now explicitly include terms beyond quadratic order.
Let $\vecz \equiv \vecx - \vecx_j$ be the displacement from image $j$, where $\vecx$ is measured from the subhalo center, so that $x_j \equiv |\vecx_j|$ is the distance between the image and the subhalo center in units of $\xi_{0,\sh}$.
Centering the image plane at $\vecx_j$, the Fermat potential of our compound lens can be written as
\begin{equation} \label{eq:phi_expand_full}
    \phi(\vecz) = \phi_j + \frac{1}{2}\vecz^T A\,\vecz - \delta \psi_{\sh}(\vecz),
\end{equation}
where $\phi_j$ is the Fermat potential evaluated at $\vecx_j$, and the Jacobian matrix
\begin{equation} \label{eq:A_total}
    A = I - \Gamma_\h(\vecu) - \Gamma_{\sh}(\vecx_j)
\end{equation}
includes the tidal matrices of the host and subhalo, and is given by \cref{eq:quadrupole_Aij}.
The quadrupole lens neglects the host potential beyond quadratic order, so the remainder
\begin{equation} \label{eq:dpsi_def}
\begin{split}
    \delta\psi_\sh(\vecz) \equiv \psi_\sh(\vecx_j+\vecz) &- \psi_\sh(\vecx_j) - \bm \alpha_\sh(\vecx_j)\cdot\vecz \\
    &- \frac{1}{2}\vecz^T\Gamma_\sh\,\vecz
\end{split}
\end{equation}
comes from the lensing potential of the subhalo only.
When the subhalo center lies far from the image, \cref{eq:phi_expand_full} is the Taylor expansion of the Fermat potential about the image.
In the opposite case, the quadratic and linear pieces are not well defined at $\vecx_j$, and we discuss the appropriate isolation of the beyond-quadratic piece in \cref{app:wo_unresolved}.

The contribution to the Fresnel integral from image $j$ is then evaluated as an average over a normalized complex Gaussian kernel $K$
\begin{align}
    F_j(w) &= F_{\mathrm{GO}, j}(w)\,\Big\langle \mathrm{e}^{-iw\,\delta \psi_{\sh}(\vecz)} \Big\rangle_K \label{eq:F_quad_exact} \\
    K(\vecz) &\equiv \frac{w \, \mathrm{e}^{i\pi n_j}}{2\pi i |\mu|^{1/2}}\,\exp\left(\frac{iw}{2}\vecz^T A \vecz\right), \label{eq:quad_kernel}
\end{align}
where $\langle \cdot \rangle _K$ denotes an average over $K$
\begin{equation}
    \langle f(\vecz) \rangle_K = \int \di ^2 \vecz \,K(\vecz)\,f(\vecz).
\end{equation}
\begin{equation}
    F_{\mathrm{GO},j}(w) = |\mu|^{1/2}\exp(iw\phi_j - i\pi n_j)
\end{equation}
is the \ac{GO} amplification factor of image $j$, $\mu = (\det A)^{-1}$ its magnification, and $n_j \in \{0, 1/2, 1\}$ its Morse index.
The Morse phase comes from the fact that each positive and negative eigenvalue of $A$ contributes a phase of $\pm \pi/4$, respectively, in the integral of the Gaussian.
We can see that the amplification factor reduces to \ac{GO} when $w\,\delta\psi_\sh \ll 1$ over the kernel $K$.

Let $\lambda_a$, $a \in\{1,2\}$, be the eigenvalues of $A$ and $\mu_a \equiv 1/\lambda_a$, so that $\mu = \mu_1\mu_2$.
The kernel has widths
\begin{equation} \label{eq:kernel_width}
    L_a \equiv \sqrt{\frac{|\mu_a|}{w}} = |\mu_a|^{1/2}\,x_F, \qquad x_F \equiv \frac{1}{\sqrt{w}},
\end{equation}
along the eigen-directions of $A$; this is the region of the lens plane sampled by the wave in forming image $j$.
Here $x_F$ is the Fresnel scale, the width of the kernel of an isolated, unmagnified image; in physical units,
\begin{equation} \label{eq:xi_F}
    \xi_F \equiv \xi_{0,\sh}\,x_F = \left[\frac{d_{\rm eff}}{2\pi f(1+z_l)}\right]^{1/2},
\end{equation}
which is independent of the choice of $\xi_{0,\sh}$.
For our fiducial geometry ($z_l = 0.5$, $z_s = 2$), $D_{\rm eff} \approx 800$~Mpc and $\xi_F = 0.09$~pc at $f = 90$~Hz.
We write $\|\bm{\mu}\| \equiv \max_a|\mu_a|$ for the largest magnification, and $L \equiv L_{\max} = \|\bm{\mu}\|^{1/2}x_F$ for the largest width of the kernel.

Let
\begin{equation}
    |\mu_{\sh}| \equiv \frac{|\mu|}{|\mu_{\h}|}
\end{equation}
be the magnification contributed by the subhalo.
If the image is sufficiently far from the induced critical curve ($x_j \sim \text{a few} \times \ell_r$), then $|\mu_\sh| \approx 1$. It is then convenient to define the host halo kernel length
\begin{equation} \label{eq:L_h}
    L_\h \equiv |\mu_{\h,t}|^{1/2}\,x_F = \left|\frac{u}{u-1}\right|^{1/2}x_F,
\end{equation}
which is independent of the properties of the subhalo aside from the length scale $\xi_{0, \sh}$.
From the definitions of $L$ and $L_\h$ it is clear that
\begin{equation} \label{eq:L_over_Lh}
    \frac{L^2}{L_\h^2} = \frac{\|\bm\mu\|}{|\mu_{\h}|} \sim |\mu_{\sh}|
\end{equation}
and $L \gg L_\h$ when the image is very close to the induced critical curve.

To summarize, we have several image-plane length scales for our problem: the impact parameter of the image $x_j$, the size of the induced lensing region $\ell$, the kernel length $L$, and the host halo kernel length $L_\h$; $L \approx L_\h$ if $x_j \gg \ell$.

\subsection{Beyond-GO expansion in powers of $1/w$} \label{app:taylor}

\Cref{eq:F_quad_exact} is exact up to the assumptions of the quadrupole lens.
We now expand the exponential in powers of $\delta\psi_\sh$:
\begin{equation} \label{eq:dpsi_series}
\begin{split}
F_j &= F_{{\rm GO},j}\,\left(1 - iw \langle \delta\psi_\sh \rangle_K -\frac{1}{2}w^2 \langle \delta\psi_\sh^2 \rangle_K + \ldots\right) \\
&= F_{{\rm GO},j} \left[ 1 + I(\vecx_j, w) \right],
\end{split}
\end{equation}
where the correction to the \ac{GO} amplification factor $I(\vecx_j, w)$ can be used to compute a waveform mismatch in \cref{eq:mismatch_def}.
Provided that this series is asymptotic, we can then find the \ac{WO} cross section from the region of $\vecx_j$ in which the mismatch exceeds a given threshold.

If the subhalo lensing potential near $\vecx_j$ is analytic, then we can write $\delta \psi_\sh$ for $x_j \gg L$ as the beyond-quadratic Taylor expansion of $\psi_\sh$ about the macro-image:
\begin{equation} \label{eq:dpsi_taylor}
\begin{split}
    \delta\psi_\sh(\vecz) = &\frac{1}{3!}\partial_{abc}\psi_\sh(\vecx_j)\,z_az_bz_c + \\
    &\frac{1}{4!}\partial_{abcd} \psi_\sh(\vecx_j)\,z_az_bz_cz_d + \ldots
\end{split}
\end{equation}
valid when the subhalo cusp is outside the kernel, such that $\psi_\sh$ is analytic inside the kernel.
From $\nabla \psi_\sh = \bar\kappa(x) \vecx$, it can be shown that the $q$th derivative (with $q \geq 3$ for beyond quadratic terms) is of order
\begin{equation} \label{eq:psi_deriv}
    \partial_{a_1 a_2 \ldots a_q} \psi_\sh(\vecx_j) \sim \frac{2\gamma(x_j)}{x_j^{q-2}} = \frac{D(x_j)}{x_j^{q-2}},
\end{equation}
where we have defined
\begin{equation} \label{eq:D_defn}
    D \equiv -\frac{\di \bar \kappa}{\di \ln x},
\end{equation}
which is related to the subhalo shear $\gamma$ via
\begin{equation}
    D = 2\gamma = 2(\bar\kappa - \kappa).
\end{equation}
For example, the first few (non-vanishing) derivatives in \cref{eq:dpsi_taylor} are given by $D$ and its derivatives
\begin{equation} \label{eq:D1_D2}
    D_1 \equiv \frac{\di \ln D}{\di \ln x}, \qquad D_2 \equiv \frac{\di D_1}{\di \ln x}
\end{equation}
such that
\begin{equation} \label{eq:TQ_axisym}
\begin{split}
    \partial_{\rho\rho\rho}\psi_\sh &= -\frac{D}{x}\left(1+D_1\right), \qquad \partial_{\rho\tau\tau}\psi_\sh = -\frac{D}{x}, \\
    \partial_{\rho\rho\rho\rho}\psi_\sh &= \frac{D}{x^2}\left(1-D_1^2-D_2\right), \qquad \partial_{\tau\tau\tau\tau}\psi_\sh = -\frac{3D}{x^2}, \\
    \partial_{\rho\rho\tau\tau}\psi_\sh &= \frac{D}{x^2}\left(1-D_1\right).
\end{split}
\end{equation}
Here, $\rho, \tau$ are the radial and tangential directions with respect to the subhalo.
For the \ac{gSIS},
\begin{equation} \label{eq:D_gSIS}
    D = kx^{-k}, \qquad D_1 = -k, \qquad D_2 = 0 \qquad \text{(gSIS)}
\end{equation}
whereas for the \ac{NFW} subhalo,
\begin{equation} \label{eq:D_NFW}
    D \approx \kappa_s, \qquad D_1\approx D_2 \approx 0 \qquad \text{(NFW)}
\end{equation}
for $x \ll 1$.

Thus, \cref{eq:dpsi_series} is written as a sum of moments $\langle z_a z_b \ldots \rangle_K$, which can be evaluated using Wick's theorem.
The second moment is
\begin{equation} \label{eq:second_moment}
    \langle z_az_b\rangle_K = \frac{i\mu_{ab}}{w},
\end{equation}
where $\bm{\mu} \equiv A^{-1}$ is the magnification tensor of image $j$.
Odd moments vanish, and Wick's theorem gives the higher moments as a sum of products of the second moment:
\begin{equation} \label{eq:wick}
    \langle z_{a_1}\cdots z_{a_{2p}}\rangle_K = \sum_{\text{pairings}} \;\prod_{\text{pairs }(a_i,a_j)} \frac{i\mu_{a_ia_j}}{w},
\end{equation}
where the sum is taken over all $(2p-1)!!$ ways to group $a_1, \ldots, a_{2p}$ into pairs.
Each product of $p$ pairs is bounded by $(\|\bm{\mu}\|/w)^p$, such that
\begin{equation}
    |\langle z_{a_1}\cdots z_{a_{2p}}\rangle_K| \leq (2p-1)!! \left(\frac{\|\bm{\mu}\|}{w} \right)^p.
\end{equation}

\Cref{eq:dpsi_series} can therefore be written as a series expansion in $1/w$,
\begin{equation} \label{eq:1w_series}
    F_j = F_{\rm{GO}, j} \left( 1 + \frac{i\mathcal{C}^{(1)}}{w} - \frac{\mathcal{C}^{(2)}}{w^2} + \ldots \right).
\end{equation}
To collect the terms, consider a term of $w^m \langle \delta \psi_\sh^m \rangle_K$ built as the product of $m$ Taylor terms of \cref{eq:dpsi_taylor}, of orders $q_1,\ldots,q_m$, which contain $2p = \sum_i q_i$ powers of $z$.
The term is of order
\begin{equation}
    w^m \left(\frac{\|\bm{\mu}\|}{w}\right)^p\,\prod_{i=1}^{m}\left(\frac{D}{x_j^{q_i-2}}\right) = (\|\bm{\mu}\|D)^m\left[\|\bm{\mu}\|\left(\frac{x_F}{x_j}\right)^2\right]^{n},
\end{equation}
where $n \equiv p - m$ and we have neglected factors of order unity.
The series in $(1/w)^n$ thus depends on two dimensionless numbers,
\begin{equation} \label{eq:g_eta}
\begin{split}
    g &\equiv \|\bm{\mu}\|\,D(x_j) = 2\|\bm{\mu}\|\gamma(x_j), \\
    \eta &\equiv \|\bm{\mu}\|\left(\frac{x_F}{x_j}\right)^2 = \left(\frac{L}{x_j}\right)^2.
\end{split}
\end{equation}
Each power of $1/w$ costs a factor $\eta$, the area of the kernel relative to the square of the distance to the subhalo center, and each power of $\psi_\sh$ costs a factor $g$, the shear of the subhalo amplified by the magnification of the image.
Because each $q_i \geq 3$, $2p \geq 3m$ and therefore $m \leq 2n$.
The term of order $(1/w)^n$ is therefore a sum
\begin{equation} \label{eq:C_coeffs}
    \frac{\mathcal{C}^{(n)}}{w^n} = \eta^n\sum_{m=1}^{2n}c_{nm}\,g^m
\end{equation}
with coefficients $c_{nm}$ of order unity.

The leading order term of order $1/w$ has $n = 1$, and therefore $m \in \{1, 2\}$.
The $m = 1$ and $m=2$ terms consist of fourth derivatives and the square of third derivatives. Evaluating the derivatives, as well as the fourth and sixth moments of $K$ with \cref{eq:wick}, yields
\begin{equation} \label{eq:C1_general}
\begin{split}
    \mathcal{C}^{(1)} = \;&\frac{1}{8}\,\partial_{abcd}\psi_\sh\,\mu_{ab}\mu_{cd} \\
    &+ \frac{1}{8}\,\partial_{abc}\psi_\sh\,\partial_{def}\psi_\sh\,\mu_{ab}\mu_{de}\mu_{cf} \\
    &+ \frac{1}{12}\,\partial_{abc}\psi_\sh\,\partial_{def}\psi_\sh\,\mu_{ad}\mu_{be}\mu_{cf},
\end{split}
\end{equation}
with all derivatives evaluated at $\vecx_j$.
For an axisymmetric subhalo and an image on $x_t$ or $x_r$ (such that $\bm\mu$ is diagonal), \cref{eq:C1_general} can be simplified to
\begin{equation} \label{eq:C1_axis}
\begin{split}
    \mathcal{C}^{(1)}(x) = \;&\frac{D}{8x^2}\Big[(1 - D_1^2 - D_2)\mu_\rho^2 \\
    &\qquad\quad + 2(1-D_1)\mu_\rho\mu_\tau - 3\mu_\tau^2\Big] \\
    &+ \frac{D^2\mu_\rho}{72x^2}\Big[9\left((1+D_1)\mu_\rho + \mu_\tau\right)^2 \\
    &\qquad\quad + 6(1+D_1)^2\mu_\rho^2 + 18\mu_\tau^2\Big],
\end{split}
\end{equation}
where $\rho, \tau$ are the radial and tangential directions with respect to the subhalo. For our compound lens, the corresponding directional magnifications are given by
\begin{equation} \label{eq:mu_axis}
    \mu_\rho^{-1} = \mu_{\h,\rho}^{-1} - \bar\kappa(x) + D(x), \qquad \mu_\tau^{-1} = \mu_{\h,\tau}^{-1} - \bar\kappa(x).
\end{equation}
Recall that $\lambda_{\h,\rho}$ and $\lambda_{\h,\tau}$ are the eigenvalues of the host Jacobian along the $\rho$ and $\tau$ directions: $(\lambda_{\h,\rho},\lambda_{\h,\tau}) = (1-1/u,\,1)$ on the $x_t$ axis and $(1,\,1-1/u)$ on the $x_r$ axis.

\subsection{Validity of the expansion} \label{app:taylor_validity}

From \cref{eq:C_coeffs} we can see that the dominant term at order $n$ is $g\,\eta^n$ for $g < 1$ and $(g^2\eta)^n$ for $ g > 1$.
The expansion in $1/w$ is therefore asymptotic for $\eta \ll 1$ and $g^2\eta \ll 1$.
Because both $\eta$ and $g$ are proportional to $\|\bm\mu\|$, they both grow without bound as the image approaches the induced critical curve.

Intuitively, because our Taylor expansion is a correction to \ac{GO}, the validity of our expansion rests on the lens geometry being sufficiently ``close'' to \ac{GO}. This means that the series ought to be asymptotic unless the image is very close to the induced critical curve.
In this section, we derive the conditions under which our expansion is valid and show that, as is consistent with intuition, the validity of \ac{GO} is controlled by whether the Fresnel scale $x_F$ can resolve the lensing region of the subhalo.

We make use of the fact that on the induced critical curve, an eigenvalue $\lambda$ of the compound-lens Jacobian of \cref{eq:quadrupole_Aij} vanishes, and $\|\bm\mu\|$ diverges.
We can then expect \ac{GO} to hold perturbatively for images that are sufficiently far from the critical curve.

For images $x_j$ on the radial and tangential axes of the host halo, the problem is simplified from $\bm\mu$ being diagonal and given by \cref{eq:mu_axis}.
Equivalently, we solve for intersections of the critical curve with the axes.
From \cref{eq:critical_xr,eq:critical_xt}, any crossing $\ell_c$ of the induced critical curve with an axis satisfies $\lambda_c = \lambda_{\sh, c} + \lambda_{\h, c} - 1 = 0$ for $c \in \{\rho, \tau\}$, where
$\rho = r$ for crossings with the $r$-axis and $\rho = t$ for crossings with the $t$-axis.
Substituting in the subhalo lensing quantities, these are
\begin{equation} \label{eq:crossing_types}
\begin{aligned}
    \lambda_\tau(\ell_c) &= \lambda_{\h,\tau} - \bar\kappa(\ell_c) = 0\\
    \lambda_\rho(\ell_c) &= \lambda_{\h,\rho} - \bar\kappa(\ell_c) + D(\ell_c) = 0.
\end{aligned}
\end{equation}
We will refer to these as $\tau$ and $\rho$ crossings, respectively, for the subhalo's induced tangential and radial critical curves.

We are interested in solving for a critical $x_*$ that bounds the failure region such that our expansion in \cref{eq:1w_series} is valid for $x \gtrsim x_*$.
It is then useful to define the derivative $ \Lambda_c \equiv \di\lambda_c/\di\ln x$ evaluated at $x = \ell_c$, such that
\begin{equation} \label{eq:lambda_delta}
\lambda_c(x_j) = \mu_c(x_j)^{-1} \approx \Lambda_c \ln(x_j/\ell_c) 
\end{equation}
 $\Lambda_c$ therefore controls how quickly the magnification diverges at the critical curve.
\Cref{eq:crossing_types} yields
\begin{equation} \label{eq:Lambda_c}
\begin{aligned}
    \Lambda_\tau &= D(\ell_\tau)  \\
    \Lambda_\rho &= D(\ell_\rho)\,|1 + D_1(\ell_\rho)|.
\end{aligned}
\end{equation}
Note that \cref{eq:lambda_delta} holds in general for $|D_1\ln(x_j/\ell_c)| \ll 1$, and from \cref{eq:D_NFW} holds for all diffuse \ac{NFW} subhalos.

We can then substitute \cref{eq:lambda_delta} to write $\eta$ as
\begin{equation} \label{eq:eta}
\eta \approx \frac{1}{|\Lambda_c\,\ln(x_j/\ell_c)|}\left(\frac{x_F}{x_j}\right)^2.
\end{equation}
For the parameter $g^2 \eta$, note that the terms of order $(g^2 \eta)^n$ arise from the terms with the maximum $m=2n$ in \cref{eq:C_coeffs}, which are the products of $2n$ cubic terms.
Thus, we can place a tighter estimate on $g^2 \eta$ than our estimate of \cref{eq:psi_deriv}.
In particular, at a $\rho$ crossing, the third derivative of the subhalo potential along the diverging eigendirection is
\begin{equation}
|\partial_{\rho\rho\rho}\psi_\sh(\ell_\rho)| = |D(1+D_1)|/x= \Lambda_\rho/x
\end{equation}
from \cref{eq:TQ_axisym}, compared to $D/x$ from \cref{eq:psi_deriv}.
We therefore generalize $g$ to
\begin{equation} \label{eq:g_c}
    g_c \equiv \|\bm\mu\|\,\Lambda_c(\ell_c),
\end{equation}
which reduces to $g = \|\bm\mu\| D$ at a $\tau$ crossing. 
Because $g^2 \eta \propto \|\bm\mu\| ^3$, it is the binding condition near the critical curve. 
We then have
\begin{equation} \label{eq:g_eta_cusp}
\begin{split}
    g_c^2\eta &\approx \frac{1}{\Lambda_c\,|\ln(x_j/\ell_c)|^3} \left(\frac{x_F}{x_j}\right)^2.
\end{split}
\end{equation}
In this case, the region where the expansion is not asymptotic is given by an annulus around the critical curve.
Let $x_j = \ell_c(1 + \delta)$, such that $\delta$ is the fractional distance of the image from the crossing. 
Then, $g_c^2 \eta < 1$ is equivalent to $|\delta| > |\delta_{*, c}|$, with $\delta_{*, c}$ satisfying $(1+\delta_{*,c})^2\ln^3(1+\delta_{*,c}) = \Lambda_c^{-1}(x_F/\ell_c)^2$, or equivalently
\begin{equation}  \label{eq:delta_star_g2eta}
\begin{split}
    \delta_{*,c} &= \exp\left[\frac{3}{2}W_0\left(\frac{2}{3\Lambda_c^{1/3}}\left(\frac{x_F}{\ell_c}\right)^{2/3}\right)\right] - 1 \\
    &\underset{\delta_{*,c} \ll 1}{\approx} \frac{1}{\Lambda_c^{1/3}}\left(\frac{x_F}{\ell_c}\right)^{2/3},
\end{split}
\end{equation}
Far from the critical curve, $g_c = |\ln(x/\ell_c)|^{-1} < 1$ for $x > \mathrm{e}\,\ell_c$, so that $\eta$ is instead the binding condition.
In this case, we require $x > x_*$ with $x_*$ satisfying 
\begin{equation}
     \ln(x_*/\ell_c) = \frac{1}{\Lambda_c}\left(\frac{x_F}{x_*}\right)^2
\end{equation}
or equivalently
\begin{equation} \label{eq:x_star_eta}
\begin{split}
    x_{*,c} &=
    \ell_c \exp\left[
        \frac{1}{2}
        W_0\left(
            \frac{2x_F^2}{\Lambda_c \ell_c^2}
        \right)
    \right]  \qquad \left(\ell_c < \frac{x_F}{\mathrm{e}\sqrt{\Lambda_c}} \right).
\end{split}
\end{equation}
Note that because $x_{*,c}$ satisfies $\eta(x_{*,c})=1$, $x_{*,c}= x_F \|\bm\mu\|^{1/2} = L(x_{*,c})$, the length of the kernel evaluated at the magnification $\mu(x_*)$. Therefore, $x_*$ can be interpreted as a self-consistent lensing kernel length for subhalos with $\delta_* \gg 1$.

This allows us to construct a piecewise function for $\delta_{*,c}$ such that $\max(\eta, g_c^2\eta) < 1$ if and only if $|\delta| > \delta_{*,c}$:
\begin{equation} \label{eq:delta_star}
    \delta_{*,c} = \begin{cases}
        \exp\left[\frac{3}{2}W_0\left(\frac{2}{3\Lambda_c^{1/3}}\left(\frac{x_F}{\ell_c}\right)^{2/3}\right)\right] - 1 \quad & \ell_c \geq \frac{x_F}{\mathrm{e}\sqrt{\Lambda_c}} \\
        \exp\left[
        \frac{1}{2}
        W_0\left(
            \frac{2x_F^2}{\Lambda_c \ell_c^2}
        \right)\right] - 1  &  \ell_c < \frac{x_F}{\mathrm{e}\sqrt{\Lambda_c}}.
    \end{cases}
\end{equation}
One can check that this function is continuous, with $\delta_{*,c} = \mathrm{e} - 1$ at the break.

We now evaluate $\delta_{*,c}$ for each of our subhalo models.
For \ac{NFW} subhalos, $\Lambda_c=\kappa_s$ for both $\rho, \tau$ crossings, and
\begin{alignat}{2}
\ell_c &\approx 2 \exp \left(-\frac{1}{2}-\frac{1}{|\mu_\h| \kappa_s}\right) \quad & \text{(NFW, minimum)} \label{eq:ellc_NFW_min} \\
\ell_c = x_E &=  2 \exp \left(-\frac{1}{2}-\frac{1}{\kappa_s}\right) & \text{(NFW, saddle)},
\end{alignat}
recalling that the \ac{NFW} lensing region near saddle macro-images is not magnified by the host halo.
\Cref{eq:ellc_NFW_min} holds for $|\mu_\h|\kappa_s \lesssim 1$; in practice, we evaluate $\ell$ using the exact piecewise expressions for the \ac{NFW} lensing quantities as described in \cref{ssec:NFW}.

For \ac{gSIS} subhalos near minimum macro-images, the length scale of the induced lensing region is given by \cref{eq:ell_gSIS} such that $D(\ell_c)=k\ell_c^{-k} = k/|\mu_\h|$, and therefore
\begin{equation}
    \ell_c = |\mu_\h|^{1/k}, \qquad \Lambda_c(\ell_c) = \frac{k}{|\mu_\h|} \qquad \text{(gSIS, minimum)}.
\end{equation}
Near saddle macro-images, the induced critical curve of the \ac{gSIS} consists of two lobes on the $t$-axis, which cross the axis at $\tau$ and $\rho$ crossings $\ell_\tau = x_E = 1$ and $\ell_\rho = [(k-1)|\mu_\h|]^{1/k}$.
Evaluating $\delta_*$ at the $\tau$ crossing, we have
\begin{equation} \label{eq:ellc_gSIS_saddle}
    \ell_c = x_E=1, \qquad \Lambda_c(1) = k \qquad \text{(gSIS, saddle)}.
\end{equation}
For all cases, we evaluated $\delta_{*, c}$ at a C-point (cusp, see \cref{fig:caustics}) of the critical curve.
As we will see, images near C-points are mapped to a larger region in the source plane, which makes it a more optimistic estimate for cross-sections.
We have checked that this choice changes $\delta_*$ by only order unity for all four cases in \crefrange{eq:ellc_NFW_min}{eq:ellc_gSIS_saddle} across the magnification range that we consider. $\delta_*$ therefore remains a robust parameter for classifying how well a subhalo can be described perturbatively by \ac{GO}.

In general, we have seen that the parameter that controls whether or not the lensing can be described as a perturbation from \ac{GO} is a function of the ratio $x_F / \ell_c$, the ratio of the Fresnel scale to the size of the induced lensing region, with a factor $\Lambda_c^{-1/3}$ that depends on the profile of the subhalo at the crossing.
Lensing by subhalos with $\delta_* \ll 1$ can be described as a perturbation from \ac{GO} everywhere except for a small region of fractional distance $\delta_*$ from the induced critical curve.
Thus, subhalos with $\delta_* \ll 1$ have lensing well-described by \ac{GO} nearly everywhere, whereas subhalos with $x_* \gg \ell_c$ ($\delta_* \gg 1$) are unresolved by the wave and the lensing cannot be described by a perturbation to \ac{GO} in a region that can be significantly larger than the subhalo's \ac{GO} strong lensing region. 

In \cref{fig:delta_star}, we plotted $\delta_*$ as a function of subhalo mass.
As argued in the main text, \ac{GO} is adequate for all \ac{SIDM} collapsed subhalos considered in our \ac{SHMF}, while nearly all \ac{NFW} subhalos near saddle macro-images are unresolved at $f_0=90$ Hz.
Therefore, the branch in \cref{eq:x_star_eta} only matters for \ac{NFW} subhalos, as $\delta_* \ll 1$ for all \ac{SIDM} collapsed subhalos and therefore the inequality in \cref{eq:x_star_eta} is never satisfied.
\ac{NFW} subhalos range from well-resolved to completely unresolved, depending on the mass and host halo magnification.
Note that $x_*$ being large does not necessarily imply that \ac{WO} will always be detectable for $x < x_*$.
The Taylor expansion fails for $x < x_* \approx L$ from the subhalo center only because the non-analytic cusp of the subhalo lies inside the kernel.
The diffraction itself may not be large, as we can expect the distortion in \cref{eq:F_quad_exact} to be small as long as $\delta\psi_\sh$ is small over the kernel.
In the next section, we show that unresolved subhalos with very large $x_* \gg \ell_c$ cannot measurably diffract the wave.
In general, \ac{WO} is important only for small subhalos with lensing regions $\ell \sim x_F$, which have negligible cross-sections compared to the \ac{GO} cross-sections of large, well-resolved subhalos.

\subsection{Unresolved subhalos} \label{app:wo_unresolved}

For subhalos with $\delta_* \gg 1$, our expansion in $1/w$ fails within $x_* = L(x_*)$ of the subhalo center, and cannot capture the fact that subhalos much smaller than the Fresnel scale cannot significantly diffract \acp{GW}.
Instead of a Taylor expansion, we instead expand directly in powers of the subhalo potential $\delta\psi_\sh$.
In this section, we only treat \ac{NFW} subhalos, as \ac{gSIS} subhalos in our mass range have $\delta_* \ll 1$.

Recall that $\delta\psi_\sh$ was defined as the beyond-quadratic portion of the lensing potential $\psi_\sh$, as the quadratic part of $\psi_\sh$ contributes a frequency-independent magnification which was absorbed into the kernel. That is, the Jacobian $A$ in the kernel $K$ of \cref{eq:quad_kernel} included the magnification from the subhalo.
Because the Taylor expansion of $\psi_\sh$ is not well-defined near $x=0$, the quadratic piece of $\psi_\sh(\vecx_j)$ cannot be removed entirely for $x_j \lesssim x_*$.
We opt to instead absorb the mean convergence of the subhalo within the kernel scale $x_*$, which we recall satisfies
\begin{equation}
x_* = \sqrt{\|\bm\mu\|(x_*)} \,x_F.
\end{equation}
Thus, we take the lensing potential remainder to be
\begin{equation}
\begin{split}
    \delta\psi_\sh(\vecz) &= \psi_\sh(\vecz) - \frac{1}{2}\bar\kappa(x_*)z^2 
\end{split}
\end{equation}
where
\begin{align}
    \psi_{\sh}(x) &= \frac{\kappa_s}{2} x^2 \ln \left( \frac{2}{x} \right) \label{eq:nfw_psish} \\
    \bar\kappa(x) &= \kappa_s \left[ \ln \left( \frac{2}{x} \right) - \frac{1} {2} \right] \label{eq:nfw_bar_kappa}
\end{align}
for \ac{NFW} subhalos with $x \ll 1$.
The Fresnel integral is then expanded as
\begin{equation} \label{eq:born}
\begin{split}
    F &= F_{*, {\rm GO}}\left\langle \mathrm{e}^{-iw\delta\psi_\sh(\vecz)}\right\rangle_{K_*} 
\end{split}
\end{equation}
where the \ac{GO} amplification factor $F_{*, {\rm GO},j}$ and kernel $K_*$ include both the host halo magnification and subhalo mean convergence\footnote{Note that the first-order term of the expansion in \cref{eq:born} without including the subhalo's convergence is equivalent to the Born approximation for the compound lens system studied in ref.~\cite{Oguri:2022zpn}.}, such that
\begin{equation} \label{eq:bar_mu}
    \mu_{*, \{t, r\}} = [\lambda_{\h,\{t, r\}} - \bar\kappa(x_*)]^{-1}.
\end{equation}
Because $\mu_*$ and $F_{*, {\rm GO}}$ are now functions of $x_* \propto w^{-1/2}$\footnote{Strictly speaking, there is a dependence of $\|\bm\mu_*\|$ on $w$ which changes $\epsilon$ in \cref{eq:Fborn_tilt} by a factor $[1 + 1/(2\ln(1+\delta_*))]^{-1} \approx 1$ for $\delta_* > \mathrm{e} - 1$. We neglect this factor.}, the leading order frequency-dependent distortion is actually given in the frequency dependence of $F_{*, {\rm GO},j}$ via
\begin{equation} \label{eq:Fborn_tilt}
\begin{split} 
 F &= F_{*, \rm GO}(w_0)\left(1 + \epsilon \ln \frac{w}{w_o}\right) \\
    \epsilon &= \frac{1}{2}\frac{\di \ln \mu_*}{\di \ln w}\Big|_{w = w_0},
\end{split}
\end{equation}
which from \cref{eq:nfw_bar_kappa} is given by
\begin{equation} 
\epsilon = \frac{\kappa_s}{4}\,\mathrm{Tr}\,\bm{\mu}_*(w_0).
\end{equation}

Now, consider an image at small impact parameter $\vecx\approx0$, which we use to characterize whether or not a small subhalo can produce a detectable frequency-dependent distortion.
First, we check that \cref{eq:Fborn_tilt} is indeed the leading order frequency-dependent component of the Fresnel integral.
We can check that the next term $w \langle \delta\psi_\sh \rangle$ only renormalizes $F_{\rm GO}(w_0)$, rather than introduce a further frequency-dependent distortion.
Taking $\vecz \to \vecx$, \cref{eq:nfw_psish,eq:nfw_bar_kappa} yield
\begin{equation} \label{eq:NFW_dpsish}
    \delta\psi_\sh(\vecx) = \frac{\kappa_s}{2}x^2\left[\ln\left(\frac{x_*}{x}\right) + \frac{1}{2}\right].
\end{equation}

Next, we make use of the fact that the rescaling $\vecx = \bm s/\sqrt{w}$ makes the kernel $K_*$ frequency-independent, i.e., $\langle s_as_b\rangle = i\mu_{*, ab}$ and in general $\langle f(s) \rangle_{K_*}$ is frequency-independent for any function $f$.
\cref{eq:NFW_dpsish} can then be rewritten as
\begin{equation} \label{eq:NFW_rescale}
    w\,\delta\psi_\sh(\vecx) = \frac{\kappa_s}{2}s^2\left[\ln\left(\frac{\|\bm\mu_*\|^{1/2}}{s}\right) + \frac{1}{2}\right],
\end{equation}
where we have used $\sqrt{w}\,x_*(w) = \|\bm\mu_*\|^{1/2}$.
The frequency dependence of $\langle w\,\delta\psi_\sh\rangle_{K_*}$ therefore only enters through $\mu_*$ via \cref{eq:Fborn_tilt}.

In order for the rest of the series to be small, we require $w\delta\psi_\sh$ to be small over $K_*$, which from \cref{eq:NFW_rescale} is
\begin{equation} \label{eq:chi_def}
    w \langle \delta\psi_\sh \rangle_{K_*} \sim \kappa_s\|\bm\mu_*\| = D\|\bm\mu_*\|.
\end{equation}
Recalling the definition of $D$ in \cref{eq:D_defn}, we also have
\begin{equation}
\begin{split}
    \bar\kappa(x_*)= -D\ln(x_*/\ell_c) + \bar \kappa(\ell_c).
\end{split}
\end{equation}
Recall also that at the $\tau$-crossings at which we evaluated $\ell_c$ for both \ac{NFW} minimum and saddle macro-images, $\bar\kappa(\ell_c) = \lambda_{\h,\tau}$. It follows from \cref{eq:bar_mu} that
\begin{equation}
    \|\bm\mu_*\| = \frac{1}{D\ln(1+\delta_*)}, \qquad  w \langle \delta\psi_\sh \rangle_{K_*} \sim \frac{1}{\ln(1+\delta_*)}
\end{equation}
and therefore \cref{eq:Fborn_tilt} is the leading order frequency dependence for subhalos with $\delta_* \gtrsim \mathrm{e} - 1$. 
This expansion therefore complements the Taylor expansion in $1/w$ discussed in the previous sections.
The two expansions also agree at their common boundary: at $x_j = x_*$, the leading term of the $1/w$ expansion is $|C| \sim g_c = 1/\ln(1+\delta_*)$, while $\epsilon \sim \kappa_s \|\bm\mu_*\| = 1/\ln(1+\delta_*)$.

\begin{figure}[t]
    \centering
    \includegraphics[width=0.48\textwidth]{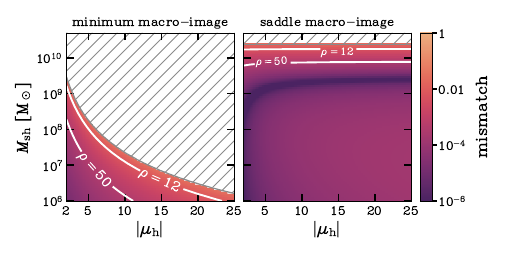}
    \caption{\label{fig:center_nfw}
    Mismatch of an image at the center of \ac{NFW} subhalos near minimum (left) and saddle (right) macro-images, as computed with \cref{eq:Fborn_tilt}, assuming the same lens geometry as in \cref{fig:delta_star}.
    Subhalos with $\delta_* < \mathrm{e} - 1$ are hashed out, for which this approximation is invalid. 
    The white lines indicate the boundaries above which the diffraction is detectable at $\rho=12$ and $\rho=50$.}
\end{figure}

We then again evaluate the mismatch maximized over the amplitude, phase, and coalescence time as given in \cref{eq:mismatch_def}.
For the tilt $I = \epsilon\ln f$ in \cref{eq:Fborn_tilt} of our fiducial waveform, $1 - \mathcal{M}^2 = 0.49\,\epsilon^2$, so that \cref{eq:det_criterion} becomes
\begin{equation} \label{eq:eps_th}
    \epsilon \geq \epsilon_{\rm th} = \frac{1.43}{\rho}.
\end{equation}
\Cref{fig:center_nfw} shows the resulting mismatch computed from a macro-image at the subhalo center to leading order in $\delta\psi_\sh$. 
Distortions are detectable in a band around $\delta_* \sim 1$, which increases in depth with \ac{SNR}.
As we will describe in the next section, we use this criterion to determine whether the region within $x_*$ of the center of a subhalo with $\delta_* > \mathrm{e} - 1$ contributes to the cross-section at a given \ac{SNR}.

\subsection{Wave optics cross section} \label{app:wo_xsec}

Finally, we put all of our previous results together and describe how we compute an approximate \ac{WO} cross-section.
First, recall our expansion in $1/w$ in \cref{app:taylor}.
Because we are solving for the image position $\vecx_j$ at which the mismatch reaches the threshold, $I(\vecx_j, w_0) \ll 1$ and the first order correction
\begin{equation} \label{eq:first_order_I}
    I = \frac{i\mathcal{C}^{(1)}(\vecx_j)}{w}+ \mathcal{O}\left(\frac{1}{w^2}\right)
\end{equation}
suffices as an estimate of the distortion, provided that the series is asymptotic at $\vecx_j$.
Now, let
\begin{equation} \label{eq:a_def}
    C \equiv \frac{\mathcal{C}^{(1)}}{w_0} = \mathcal{C}^{(1)}\,\frac{\xi_F^2(f_0)}{\xi_{0,\sh}^2}
\end{equation}
be the leading-order phase correction evaluated at the reference frequency $f_0=90$ Hz.
For a $I\propto 1/f$ distortion, the mismatch criterion in \cref{eq:det_criterion} can be evaluated as a threshold in $C$:
\begin{equation} \label{eq:a_th}
    |C| \geq C_{\rm th} = \frac{1.66}{\rho}.
\end{equation}
This assumes that the series is asymptotic; the region this fails can be computed by finding the region in which
\begin{equation} \label{eq:asymp_th}
    \max(\eta, g^2_c\eta) > 1
\end{equation}
using \cref{eq:eta,eq:g_c} as described in \cref{app:taylor_validity}.

\begin{figure*}[t]
    \centering
    \includegraphics[width=0.49\textwidth]{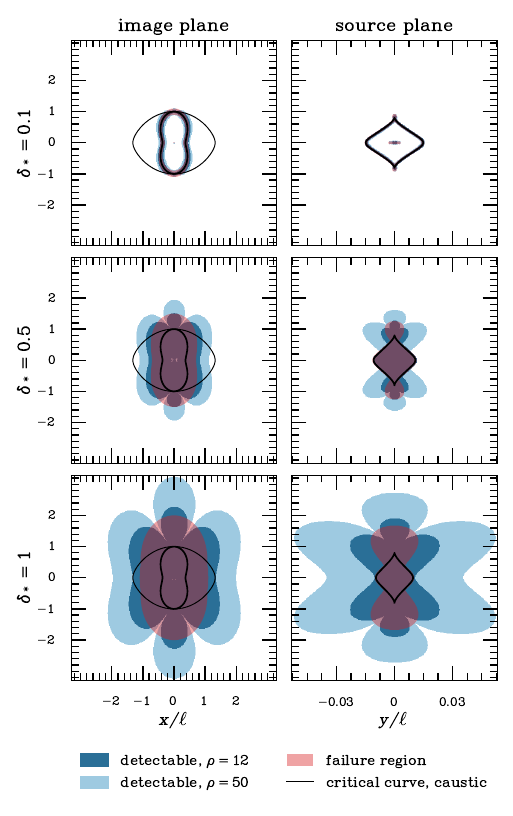}   %
    \caption{\label{fig:wo_regions}
    \ac{WO} lensing regions in the image (left) and source (right) planes evaluated at $f_0=90$ Hz for subhalos with $\delta_*=0.1$, $\delta_*=0.5$, and $\delta_*=1$ (top, middle, and bottom, respectively). For a fiducial lens geometry of $z_l=0.5$, $z_s=2$, this corresponds to a subhalo mass of $M_\sh=\{13,\, 3.8,\, 2.5\} \, \cdot 10^{8}~\Msun$, respectively, at the Diemer-Joyce median concentration \cite{Diemer:2018vmz}.
    The region of detectable distortions in the image-plane as computed by the first-order beyond-\ac{GO} correction (\cref{eq:a_def}) are shown in blue for $\rho=12$ and $\rho=50$, whereas the region in which the series fails to be asymptotic (\cref{eq:asymp_th}) is shown in red.
    The critical and caustic curves are shown in black.
    For $\delta_* \ll 1$, \ac{WO} is important for only a thin annulus; for $\delta_* \gtrsim 1$, the \ac{WO} cross-section can exceed the \ac{GO} cross-section.
    Note that the units of each row are not the same, as each row is scaled to its own length scale $\ell$ as defined in \cref{eq:ell_NFW}.
    }
\end{figure*}

\Cref{fig:wo_regions} shows example \ac{WO} cross-sections in both the image and source plane for a \ac{NFW} subhalo at $u=1.25$ ($\mu_\h=5$) with $\delta_*=0.1$, $\delta_*=0.5$, and $\delta_*=1$.
The region of significant \ac{WO} lensing as given by \cref{eq:a_th} is shown in blue for $\rho=12$ and $\rho=50$, while the region in which the expansion fails to be asymptotic as given by \cref{eq:asymp_th} is shown in red.
As one would expect, the \ac{WO} region in the image plane is a thin annulus around the critical curve for $\delta_* \ll 1$ and extends well outside the critical curve for $\delta_* \gtrsim 1$.
In the source plane, they map to lobes which extend out of the cusp.
This is because a source just outside a fold caustic has its single image far from the critical curve, where the distortion is weak, whereas the single image of a source just outside a cusp lies close to the critical curve.
This is also why the region of multiple imaging, given by the outer black curve in the image plane, stretches along the fold direction.
Both image plane curves map back onto the caustic in the source plane.
It is only when the \ac{WO} region in the image plane extends past the outer curve, as is the case for the $\delta_*=1$ subhalo for $\rho=50$, that the \ac{WO} region stretches out along the fold direction as well.

Recall that \cref{eq:asymp_th} is equivalent for a source near a cusp to requiring $|\delta| > \delta_*$ for $\delta_*$ given in \cref{eq:delta_star}, where $\delta$ is defined as the relative image position such that $x \equiv \ell_c(1 + \delta)$ with $\ell_c$ given by \crefrange{eq:ellc_NFW_min}{eq:ellc_gSIS_saddle}.
For any region that is characterized by a fractional distance $\Delta \lesssim 1$ from the critical curve, the cross-section scales as
\begin{equation}
    \mathcal{A}_{\rm WO} \sim \Delta^2\,\mathcal{A}_{\rm GO},
\end{equation}
which, for example, matches the failure region cross-sections in \cref{fig:wo_regions} for $\Delta=\delta_*$; this scaling follows from the Jacobian scaling as $|\mu|^{-1} \sim \Delta$ near the critical curve.
We can therefore generalize this idea to the Taylor expansion criterion in \cref{eq:a_th}, and find $\delta_{C}(\rho)$ such that \cref{eq:a_th} is saturated at image position $\vecx_C$ along the direction of the cusp such that $x_C = \ell_c[1 + \delta_{C}(\rho)]$.
The \ac{WO} region is then characterized by $\Delta \equiv \max(\delta_*, \delta_C)$.

To fix the coefficient and to extend the scaling to $\Delta \gtrsim 1$, we compute the cross-section by integrating the Jacobian over the annulus between the critical curve and the boundary of the \ac{WO} region.
Approximating the critical curve as a circle of radius $\ell_c$, \cref{eq:lambda_delta} gives $|\mu(x)|^{-1} \approx \Lambda_c\,|\lambda_o|\ln(x/\ell_c)$, where $\lambda_o$ is the eigenvalue of $A$ at $\ell_c$ along the non-critical direction, such that
\begin{equation} \label{eq:A_WO_F}
\begin{split}
    \mathcal{A}_{\rm WO}(\Delta) &\approx 2\pi\int_{\ell_c\max(1-\Delta,\,0)}^{\ell_c(1+\Delta)} \frac{x\,\di x}{|\mu(x)|} = 2\pi\ell_c^2\,\Lambda_c|\lambda_o|\,G(\Delta), \\
    G(\Delta) &\equiv \int_{\max(1-\Delta,\,0)}^{1+\Delta} s\,|\ln s|\,\di s
    \\ &\approx
    \begin{cases}
        \Delta^2 & \Delta \ll 1 \\
        \frac{1}{2}(1+\Delta)^2\left[\ln(1+\Delta) - \dfrac{1}{2}\right] & \Delta \gg 1.
    \end{cases}
\end{split}
\end{equation}
For \ac{NFW} subhalos, $|\lambda_o| = 1/u$, and \cref{eq:sigma_NFW} gives $2\pi\ell_c^2\Lambda_c|\lambda_o| \approx 8\mathcal{A}_{\rm GO}$ (and likewise near saddle macro-images with $\ell_c = x_E$).

We therefore assign cross-sections by setting the cross-sections of subhalos with $\delta_* > \mathrm{e} - 1$ that do not satisfy \cref{eq:eps_th} (i.e., the subhalos for which the diffraction is not detectable at the given \ac{SNR}) to zero:
\begin{equation}
    \mathcal{A}_{\rm WO}(\rho) = 
    \begin{cases}
        0 & \delta_* > \mathrm{e}-1,~\epsilon < \epsilon_{\rm th} \\
        8 \,G(\Delta)\,\mathcal{A}_{\rm GO} & \text{otherwise}
    \end{cases} 
\end{equation}
for $\Delta = \max(\delta_*, \delta_C)$. Note that for $\Delta \gg 1$, it can be shown from \cref{eq:A_WO_F} and the expression for $\delta_* \gg 1$ in \cref{eq:delta_star_main} that the cross-section is of order $x_F^2$.

Finally, we take the \ac{WO} cross-section to be the \ac{SNR}-averaged cross-section
\begin{equation}
    \mathcal{A}_{\rm WO} \equiv \langle \mathcal{A}_{\rm WO} \rangle_\rho
\end{equation}
over the distribution in \cref{eq:p_rho}.

\begin{figure*}[b]
    \centering
    \includegraphics[width=0.95\textwidth]{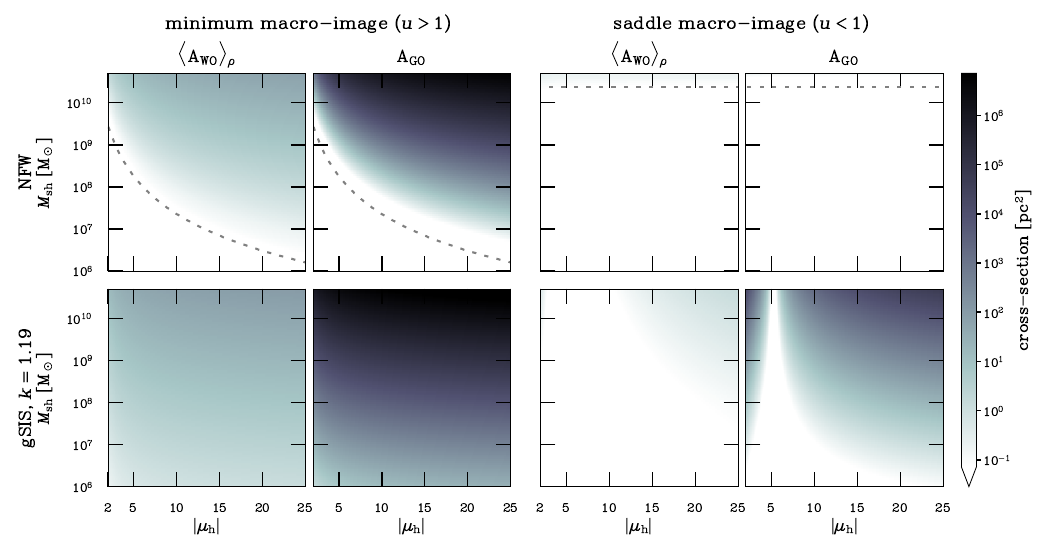}
    \caption{\label{fig:wo_area}
    The \acf{WO} and \acf{GO} lensing cross-sections as a function of $\mu_\h$ and subhalo infall virial mass assuming the same lens geometry as in \cref{fig:delta_star,fig:center_nfw}.
    The top row shows \ac{NFW} subhalos; the dotted gray line marks $\delta_*=\mathrm{e}- 1$, above which the \ac{GO} lensing region is increasingly better resolved by the Fresnel scale, and below which we can use the Born approximation described in \cref{app:wo_unresolved} to bound \ac{WO} cross-sections.
    \ac{NFW} subhalos near saddle macro-images (right) have negligible ($\lesssim 0.1~\mathrm{pc}^2$) cross-sections computed by both \ac{WO} and \ac{GO}.
    The bottom row shows \ac{SIDM} collapsed subhalos, all of which satisfy $\delta_* < 1$.}
\end{figure*}

\Cref{fig:wo_area} compares the \ac{WO} and \ac{GO} source-plane cross sections as a function of $\mu_\h$ and subhalo mass.
In all cases except for \ac{NFW} subhalos near saddle macro-images, in which both \ac{WO} and \ac{GO} cross-sections are negligible, the total \ac{GO} cross-section far exceeds the total \ac{WO} cross-section.
The \ac{WO} cross-section only exceeds the \ac{GO} cross-section for the small subhalos on the Fresnel scale with $\delta_* \sim 1$, which contribute little compared to the massive subhalos that are well-described by \ac{GO}. 

\section{Using a fixed infall redshift}
\label{app:zinfall}

The subhalo lensing quantity $\kappa_s \propto \rho_s r_s$ depends on the infall redshift only through $\bar c(M_\sh, z_{\rm infall})$.
Because $\bar c$ decreases with $z_{\rm infall}$ while $\rho_{\rm cr}(z_{\rm infall})$ increases, $\kappa_s \propto \rho_s r_s \propto \delta_c(\bar c)\, \rho_{\rm cr}(z_{\rm infall})^{2/3}/\bar c$ is not strongly sensitive to the infall redshift.
We quantify the residual sensitivity by evaluating $\kappa_s$ at the median Diemer-Joyce concentration \cite{Diemer:2018vmz}
$\bar c(M_\sh, z_{\rm infall})$ across $z_{\rm infall} \in [2,6]$, for several subhalo infall masses.

\begin{figure}[t]
    \centering
    \includegraphics[width=0.48\textwidth]{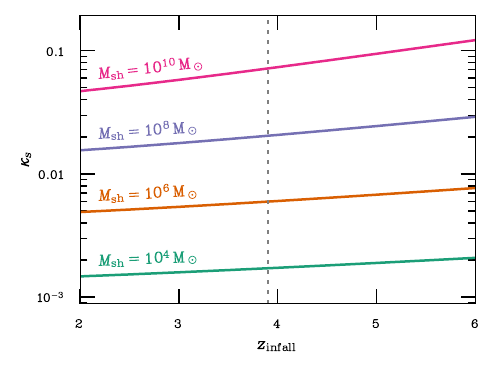}
    \caption{\label{fig:z_infall} The characteristic convergence $\kappa_s$ at the median Diemer-Joyce concentration \cite{Diemer:2018vmz} as a function of infall redshift for several subhalo infall masses.}
\end{figure}

As shown in \cref{fig:z_infall}, $\kappa_s$ varies by a factor of roughly order unity.
This is well within the astrophysical uncertainty already carried by $\Sigma_\sh$ (a factor of several at 95\% CI) and by the $\sigma_{\log_{10}c} = 0.2$~dex scatter in concentration. 
We conclude that fixing $z_{\rm infall}$ to its average value $z_l + 3.4$ for all subhalos is an adequate approximation at the level of precision required for this calculation.

\end{document}